\documentclass[a4paper,UKenglish,numberwithinsect]{lipics-v2021}
\pdfoutput=1
\hideLIPIcs
\nolinenumbers
\usepackage{microtype,mathtools,booktabs,tikz,placeins}
\usetikzlibrary{arrows.meta,positioning,decorations.pathreplacing}
\newcommand{\F}{\mathbb F}\newcommand{\Z}{\mathbb Z}

\newsavebox{\diagramBox}
\newcommand{\FitDiagram}[1]{\sbox{\diagramBox}{#1}\ifdim\wd\diagramBox>\linewidth\resizebox{\linewidth}{!}{\usebox{\diagramBox}}\else\usebox{\diagramBox}\fi}
\definecolor{phaseone}{RGB}{249,212,210}
\definecolor{phasetwo}{RGB}{218,217,249}
\definecolor{phasethree}{RGB}{204,239,211}
\definecolor{phasefour}{RGB}{211,229,248}
\definecolor{linear}{RGB}{251,231,203}
\tikzset{wire/.style={line width=.6pt},gate/.style={draw,fill=white,inner sep=2.5pt,minimum size=5.5mm}}

\newcommand{\LadderAdjacent}{\FitDiagram{$\begin{tikzpicture}[x=1cm,y=.68cm,baseline={([yshift=-.5ex]current bounding box.center)}]
\foreach \i in {0,...,1}{\draw[wire] (0,-\i)--(2.300,-\i);}
\draw[white,line width=2pt] (0.410,0)--(0.770,0);
\draw[white,line width=2pt] (0.410,-1)--(0.770,-1);
\draw[wire] (0.410,0)--(0.770,-1);\draw[wire] (0.410,-1)--(0.770,0);
\draw[wire] (1.490,0)--(1.490,-1);\fill (1.490,0) circle (1.7pt);
\node[gate,fill=linear] at (1.490,-1) {$X^{\eta}$};
\end{tikzpicture}\qquad\eta\in\{0,1\}$}}

\newcommand{\CompactStair}[1]{\begin{tikzpicture}[x=1cm,y=.52cm,baseline={([yshift=-.5ex]current bounding box.center)}]
\foreach \y in {0,-1,-3,-4}{
  \draw[wire] (-.45,\y)--(.78,\y);
  \draw[wire] (1.45,\y)--(5.85,\y);}
\ifnum#1=1
  \draw[wire,fill=linear] (.30,.24)--(.75,.24)--(.05,-4.24)--(-.40,-4.24)--cycle;
  \node at (.175,-2) {$\mathcal S^{\uparrow}$};
  \def\firsttop{-3}\def\firstbottom{-4}\def\lasttop{0}\def\lastbottom{-1}
  \def\firstlabel{\eta_1}\def\lastlabel{\eta_{j-1}}
\else
  \draw[wire,fill=linear] (-.40,.24)--(.05,.24)--(.75,-4.24)--(.30,-4.24)--cycle;
  \node at (.175,-2) {$\mathcal S^{\downarrow}$};
  \def\firsttop{0}\def\firstbottom{-1}\def\lasttop{-3}\def\lastbottom{-4}
  \def\firstlabel{\theta_1}\def\lastlabel{\theta_{j-1}}
\fi
\node at (1.10,-2) {$:=$};
\draw[white,line width=2.2pt] (1.67,\firsttop)--(2.05,\firsttop) (1.67,\firstbottom)--(2.05,\firstbottom);
\draw[wire] (1.67,\firsttop)--(2.05,\firstbottom) (1.67,\firstbottom)--(2.05,\firsttop);
\draw[wire] (2.65,\firsttop)--(2.65,\firstbottom);
\fill (2.65,\firsttop) circle (1.6pt);
\node[gate,fill=linear] at (2.65,\firstbottom) {$X^{\firstlabel}$};
\draw[white,line width=2.2pt] (4.35,\lasttop)--(4.73,\lasttop) (4.35,\lastbottom)--(4.73,\lastbottom);
\draw[wire] (4.35,\lasttop)--(4.73,\lastbottom) (4.35,\lastbottom)--(4.73,\lasttop);
\draw[wire] (5.35,\lasttop)--(5.35,\lastbottom);
\fill (5.35,\lasttop) circle (1.6pt);
\node[gate,fill=linear] at (5.35,\lastbottom) {$X^{\lastlabel}$};
\ifnum#1=1
  \draw[densely dotted,thick] (3.20,-3)--(4.05,-1);
\else
  \draw[densely dotted,thick] (3.20,-1)--(4.05,-3);
\fi
\foreach \x in {-.40,.73,1.50,5.80}{\node at (\x,-2) {$\vdots$};}
\end{tikzpicture}}

\newcommand{\CompactLadder}{\begin{tikzpicture}[x=1cm,y=.52cm,baseline={([yshift=-.5ex]current bounding box.center)}]
\foreach \y in {0,-1,-2,-4}{
  \draw[wire] (-.45,\y)--(.45,\y);
  \draw[wire] (1.15,\y)--(4.45,\y);}
\draw[wire,fill=linear] (0,.24)--(-.32,-4.24)--(.32,-4.24)--cycle;
\node at (0,-3.0) {$\mathcal L_j$};
\node at (.80,-2) {$:=$};
\draw[wire,fill=linear] (2.03,.24)--(2.48,.24)--(1.78,-4.24)--(1.33,-4.24)--cycle;
\node at (1.905,-2) {$\mathcal S^{\uparrow}$};
\draw[wire,fill=linear] (3.0,.24)--(3.45,.24)--(4.15,-2.24)--(3.70,-2.24)--cycle;
\node at (3.575,-1) {$\mathcal S^{\downarrow}$};
\foreach \x in {-.4,.4,1.2,4.4}{\node at (\x,-3) {$\vdots$};}
\node[anchor=west] at (4.55,-2) {$\ell$};
\node[anchor=west] at (4.55,-4) {$j-1$};
\end{tikzpicture}}

\newcommand{\CompactClassicalConstruction}{%
\begin{minipage}[t]{.48\linewidth}\centering
{\small (a) Adjacent step}\par\smallskip
\LadderAdjacent
\par\smallskip
$\eta=0$: SWAP only.\par
$\eta=1$: SWAP, then CNOT.
\end{minipage}\hfill
\begin{minipage}[t]{.48\linewidth}\centering
{\small (b) Ascending stair}\par\smallskip
\CompactStair{1}
\end{minipage}
\par\medskip
\begin{minipage}[t]{.48\linewidth}\centering
{\small (c) Descending stair}\par\smallskip
\CompactStair{0}
\end{minipage}\hfill
\begin{minipage}[t]{.48\linewidth}\centering
{\small (d) Ladder with partial descent}\par\smallskip
\CompactLadder
\end{minipage}}

\newcommand{\RuleFOne}{\par\smallskip\noindent\begin{minipage}[c]{.92\linewidth}\centering\FitDiagram{$\begin{tikzpicture}[x=1cm,y=.68cm,baseline={([yshift=-.5ex]current bounding box.center)}]
\foreach \i in {0,...,0}{\draw[wire] (0,-\i)--(1.620,-\i);}
\node[gate,fill=phaseone] at (0.810,0) {$R_k^{m}$};
\end{tikzpicture}\;=\;\begin{tikzpicture}[x=1cm,y=.68cm,baseline={([yshift=-.5ex]current bounding box.center)}]
\foreach \i in {0,...,0}{\draw[wire] (0,-\i)--(1.050,-\i);}
\end{tikzpicture}$}\end{minipage}\hfill\makebox[.07\linewidth][r]{\small (F$_1$)}\par}
\newcommand{\RuleBOne}{\par\smallskip\noindent\begin{minipage}[c]{.92\linewidth}\centering\FitDiagram{$\begin{tikzpicture}[x=1cm,y=.68cm,baseline={([yshift=-.5ex]current bounding box.center)}]
\foreach \i in {0,...,1}{\draw[wire] (0,-\i)--(3.220,-\i);}
\draw[white,line width=2pt] (0.410,0)--(0.770,0);
\draw[white,line width=2pt] (0.410,-1)--(0.770,-1);
\draw[wire] (0.410,0)--(0.770,-1);\draw[wire] (0.410,-1)--(0.770,0);
\draw[wire] (1.270,0)--(1.270,-1);\fill (1.270,0) circle (1.7pt);
\draw[fill=white] (1.270,-1) circle (3.6pt);\draw (1.150,-1)--(1.390,-1);\draw (1.270,-1.180)--(1.270,-0.820);
\draw[white,line width=2pt] (1.770,0)--(2.130,0);
\draw[white,line width=2pt] (1.770,-1)--(2.130,-1);
\draw[wire] (1.770,0)--(2.130,-1);\draw[wire] (1.770,-1)--(2.130,0);
\draw[wire] (2.630,0)--(2.630,-1);\fill (2.630,0) circle (1.7pt);
\draw[fill=white] (2.630,-1) circle (3.6pt);\draw (2.510,-1)--(2.750,-1);\draw (2.630,-1.180)--(2.630,-0.820);
\end{tikzpicture}\;=\;\begin{tikzpicture}[x=1cm,y=.68cm,baseline={([yshift=-.5ex]current bounding box.center)}]
\foreach \i in {0,...,1}{\draw[wire] (0,-\i)--(1.860,-\i);}
\draw[wire] (0.590,0)--(0.590,-1);\fill (0.590,0) circle (1.7pt);
\draw[fill=white] (0.590,-1) circle (3.6pt);\draw (0.470,-1)--(0.710,-1);\draw (0.590,-1.180)--(0.590,-0.820);
\draw[white,line width=2pt] (1.090,0)--(1.450,0);
\draw[white,line width=2pt] (1.090,-1)--(1.450,-1);
\draw[wire] (1.090,0)--(1.450,-1);\draw[wire] (1.090,-1)--(1.450,0);
\end{tikzpicture}$}\end{minipage}\hfill\makebox[.07\linewidth][r]{\small (B1)}\par}
\newcommand{\RuleBTwo}{\par\smallskip\noindent\begin{minipage}[c]{.92\linewidth}\centering\FitDiagram{$\begin{tikzpicture}[x=1cm,y=.68cm,baseline={([yshift=-.5ex]current bounding box.center)}]
\foreach \i in {0,...,1}{\draw[wire] (0,-\i)--(1.860,-\i);}
\node[gate,fill=phaseone] at (0.590,0) {$R_k$};
\draw[wire] (1.270,0)--(1.270,-1);\fill (1.270,0) circle (1.7pt);
\draw[fill=white] (1.270,-1) circle (3.6pt);\draw (1.150,-1)--(1.390,-1);\draw (1.270,-1.180)--(1.270,-0.820);
\end{tikzpicture}\;=\;\begin{tikzpicture}[x=1cm,y=.68cm,baseline={([yshift=-.5ex]current bounding box.center)}]
\foreach \i in {0,...,1}{\draw[wire] (0,-\i)--(1.860,-\i);}
\draw[wire] (0.590,0)--(0.590,-1);\fill (0.590,0) circle (1.7pt);
\draw[fill=white] (0.590,-1) circle (3.6pt);\draw (0.470,-1)--(0.710,-1);\draw (0.590,-1.180)--(0.590,-0.820);
\node[gate,fill=phaseone] at (1.270,0) {$R_k$};
\end{tikzpicture}$}\end{minipage}\hfill\makebox[.07\linewidth][r]{\small (B2)}\par}
\newcommand{\RuleTOne}{\par\smallskip\noindent\begin{minipage}[c]{.92\linewidth}\centering\FitDiagram{$\begin{tikzpicture}[x=1cm,y=.68cm,baseline={([yshift=-.5ex]current bounding box.center)}]
\foreach \i in {0,...,2}{\draw[wire] (0,-\i)--(2.540,-\i);}
\draw[wire] (0.590,0)--(0.590,-1);\fill (0.590,0) circle (1.7pt);
\draw[fill=white] (0.590,-1) circle (3.6pt);\draw (0.470,-1)--(0.710,-1);\draw (0.590,-1.180)--(0.590,-0.820);
\draw[wire] (1.270,-1)--(1.270,-2);\fill (1.270,-1) circle (1.7pt);
\draw[fill=white] (1.270,-2) circle (3.6pt);\draw (1.150,-2)--(1.390,-2);\draw (1.270,-2.180)--(1.270,-1.820);
\draw[wire] (1.950,0)--(1.950,-2);\fill (1.950,0) circle (1.7pt);
\draw[fill=white] (1.950,-2) circle (3.6pt);\draw (1.830,-2)--(2.070,-2);\draw (1.950,-2.180)--(1.950,-1.820);
\end{tikzpicture}\;=\;\begin{tikzpicture}[x=1cm,y=.68cm,baseline={([yshift=-.5ex]current bounding box.center)}]
\foreach \i in {0,...,2}{\draw[wire] (0,-\i)--(1.860,-\i);}
\draw[wire] (0.590,-1)--(0.590,-2);\fill (0.590,-1) circle (1.7pt);
\draw[fill=white] (0.590,-2) circle (3.6pt);\draw (0.470,-2)--(0.710,-2);\draw (0.590,-2.180)--(0.590,-1.820);
\draw[wire] (1.270,0)--(1.270,-1);\fill (1.270,0) circle (1.7pt);
\draw[fill=white] (1.270,-1) circle (3.6pt);\draw (1.150,-1)--(1.390,-1);\draw (1.270,-1.180)--(1.270,-0.820);
\end{tikzpicture}$}\end{minipage}\hfill\makebox[.07\linewidth][r]{\small (T1)}\par}
\newcommand{\RulePhase}{\par\smallskip\noindent
\begin{minipage}[c]{.92\linewidth}\centering\DirectPhaseRule
\end{minipage}\hfill\makebox[.07\linewidth][r]{\small (F$_r$)}
\par\noindent\hspace*{1em}$|A|=r,\quad 2\le r\le k+1
\quad(k\text{ equations})$\par\smallskip}
\newcommand{\RuleDZero}{\par\smallskip\noindent\begin{minipage}[c]{.92\linewidth}\centering\FitDiagram{$\zeta^m=I_0\qquad\text{(zero wires)}$}\end{minipage}\hfill\makebox[.07\linewidth][r]{\small (D0)}\par}
\newcommand{\RuleDX}{\par\smallskip\noindent\begin{minipage}[c]{.92\linewidth}\centering\FitDiagram{$\begin{tikzpicture}[x=1cm,y=.68cm,baseline={([yshift=-.5ex]current bounding box.center)}]
\foreach \i in {0,...,0}{\draw[wire] (0,-\i)--(1.860,-\i);}
\node[gate,fill=linear] at (0.590,0) {$X$};
\node[gate,fill=linear] at (1.270,0) {$X$};
\end{tikzpicture}\;=\;\begin{tikzpicture}[x=1cm,y=.68cm,baseline={([yshift=-.5ex]current bounding box.center)}]
\foreach \i in {0,...,0}{\draw[wire] (0,-\i)--(1.050,-\i);}
\end{tikzpicture}$}\end{minipage}\hfill\makebox[.07\linewidth][r]{\small (DX)}\par}
\newcommand{\RuleDXR}{\par\smallskip\noindent\begin{minipage}[c]{.92\linewidth}\centering\FitDiagram{$\begin{tikzpicture}[x=1cm,y=.68cm,baseline={([yshift=-.5ex]current bounding box.center)}]
\foreach \i in {0,...,0}{\draw[wire] (0,-\i)--(3.220,-\i);}
\node[gate,fill=phaseone] at (0.590,0) {$R_k$};
\node[gate,fill=linear] at (1.270,0) {$X$};
\node[gate,fill=phaseone] at (1.950,0) {$R_k$};
\node[gate,fill=linear] at (2.630,0) {$X$};
\end{tikzpicture}\;=\;\zeta\,\begin{tikzpicture}[x=1cm,y=.68cm,baseline={([yshift=-.5ex]current bounding box.center)}]
\foreach \i in {0,...,0}{\draw[wire] (0,-\i)--(1.050,-\i);}
\end{tikzpicture}$}\end{minipage}\hfill\makebox[.07\linewidth][r]{\small (DXR)}\par}
\newcommand{\RuleBX}{\par\smallskip\noindent\begin{minipage}[c]{.92\linewidth}\centering\FitDiagram{$\begin{tikzpicture}[x=1cm,y=.68cm,baseline={([yshift=-.5ex]current bounding box.center)}]
\foreach \i in {0,...,1}{\draw[wire] (0,-\i)--(2.540,-\i);}
\draw[wire] (0.590,0)--(0.590,-1);\fill (0.590,0) circle (1.7pt);
\draw[fill=white] (0.590,-1) circle (3.6pt);\draw (0.470,-1)--(0.710,-1);\draw (0.590,-1.180)--(0.590,-0.820);
\node[gate,fill=linear] at (1.270,0) {$X$};
\draw[wire] (1.950,0)--(1.950,-1);\fill (1.950,0) circle (1.7pt);
\draw[fill=white] (1.950,-1) circle (3.6pt);\draw (1.830,-1)--(2.070,-1);\draw (1.950,-1.180)--(1.950,-0.820);
\end{tikzpicture}\;=\;\begin{tikzpicture}[x=1cm,y=.68cm,baseline={([yshift=-.5ex]current bounding box.center)}]
\foreach \i in {0,...,1}{\draw[wire] (0,-\i)--(1.180,-\i);}
\node[gate,fill=linear] at (0.590,0) {$X$};
\node[gate,fill=linear] at (0.590,-1) {$X$};
\end{tikzpicture}$}\end{minipage}\hfill\makebox[.07\linewidth][r]{\small (BX)}\par}
\newcommand{\CompactRotationLists}{\par\smallskip{\small\bfseries Common rules: the complete linear presentation}\par\smallskip\par\smallskip\noindent\begin{minipage}[c]{.485\linewidth}\centering \RuleFOne\end{minipage}\hfill\begin{minipage}[c]{.485\linewidth}\centering \RuleBTwo\end{minipage}\par\smallskip\par\smallskip\noindent\begin{minipage}[c]{.485\linewidth}\centering \RuleBOne\end{minipage}\hfill\begin{minipage}[c]{.485\linewidth}\centering \RuleTOne\end{minipage}\par\smallskip\RulePhase\par\smallskip{\small\bfseries Affine family: add all four equations below}\par\smallskip\par\smallskip\noindent\begin{minipage}[c]{.485\linewidth}\centering \RuleDZero\end{minipage}\hfill\begin{minipage}[c]{.485\linewidth}\centering \RuleDX\end{minipage}\par\smallskip\par\smallskip\noindent\begin{minipage}[c]{.485\linewidth}\centering \RuleDXR\end{minipage}\hfill\begin{minipage}[c]{.485\linewidth}\centering \RuleBX\end{minipage}\par\smallskip}

\newcommand{\FlatExamples}{\FitDiagram{$W_2=\;\begin{tikzpicture}[x=1cm,y=.62cm,baseline={([yshift=-.5ex]current bounding box.center)}]
\draw[wire] (0,0)--(1.940,0);
\draw[wire] (0,-1)--(1.940,-1);
\draw[wire] (0.610,0)--(0.610,-1);
\node[gate,fill=phasetwo] at (0.610,0) {$P_{2}$};
\node[gate,fill=phasetwo] at (0.610,-1) {$P_{2}$};
\node[gate,fill=phaseone] at (1.330,-1) {$R_k$};
\node[gate,fill=phaseone] at (1.330,0) {$R_k$};
\end{tikzpicture}$}\par\medskip\FitDiagram{$W_3=\;\begin{tikzpicture}[x=1cm,y=.62cm,baseline={([yshift=-.5ex]current bounding box.center)}]
\draw[wire] (0,0)--(3.380,0);
\draw[wire] (0,-1)--(3.380,-1);
\draw[wire] (0,-2)--(3.380,-2);
\draw[wire] (0.610,0)--(0.610,-2);
\node[gate,fill=phasethree] at (0.610,0) {$P_{3}$};
\node[gate,fill=phasethree] at (0.610,-1) {$P_{3}$};
\node[gate,fill=phasethree] at (0.610,-2) {$P_{3}$};
\draw[wire] (1.330,-1)--(1.330,-2);
\node[gate,fill=phasetwo] at (1.330,-1) {$P_{2}$};
\node[gate,fill=phasetwo] at (1.330,-2) {$P_{2}$};
\draw[wire] (2.050,0)--(2.050,-2);
\node[gate,fill=phasetwo] at (2.050,0) {$P_{2}$};
\node[gate,fill=phasetwo] at (2.050,-2) {$P_{2}$};
\node[gate,fill=phaseone] at (2.770,-2) {$R_k$};
\draw[wire,fill=phasefour] (2.370,0.300) rectangle (3.170,-1.300);
\node at (2.770,-0.500) {$W_{2}$};
\end{tikzpicture}$}}
\newcommand{\DirectReductionExamples}{\FitDiagram{$\begin{tikzpicture}[x=1cm,y=.62cm,baseline={([yshift=-.5ex]current bounding box.center)}]
\draw[wire] (0,0)--(1.560,0);
\draw[wire] (0,-1)--(1.560,-1);
\draw[wire] (0.780,0)--(0.780,-1);
\node[gate,fill=phasetwo] at (0.780,0) {$P_{2}^{m/2}$};
\node[gate,fill=phasetwo] at (0.780,-1) {$P_{2}^{m/2}$};
\end{tikzpicture}\;=\;\begin{tikzpicture}[x=1cm,y=.62cm,baseline={([yshift=-.5ex]current bounding box.center)}]
\draw[wire] (0,0)--(1.560,0);
\draw[wire] (0,-1)--(1.560,-1);
\node[gate,fill=phaseone] at (0.780,0) {$R_k^{m/2}$};
\node[gate,fill=phaseone] at (0.780,-1) {$R_k^{m/2}$};
\end{tikzpicture}$}\par\medskip\FitDiagram{$\begin{tikzpicture}[x=1cm,y=.62cm,baseline={([yshift=-.5ex]current bounding box.center)}]
\draw[wire] (0,0)--(1.560,0);
\draw[wire] (0,-1)--(1.560,-1);
\draw[wire] (0,-2)--(1.560,-2);
\draw[wire] (0.780,0)--(0.780,-2);
\node[gate,fill=phasethree] at (0.780,0) {$P_{3}^{d_3}$};
\node[gate,fill=phasethree] at (0.780,-1) {$P_{3}^{d_3}$};
\node[gate,fill=phasethree] at (0.780,-2) {$P_{3}^{d_3}$};
\end{tikzpicture}\;=\;\begin{tikzpicture}[x=1cm,y=.62cm,baseline={([yshift=-.5ex]current bounding box.center)}]
\draw[wire] (0,0)--(4.740,0);
\draw[wire] (0,-1)--(4.740,-1);
\draw[wire] (0,-2)--(4.740,-2);
\node[gate,fill=phaseone] at (0.780,0) {$R_k^{q_3}$};
\node[gate,fill=phaseone] at (0.780,-1) {$R_k^{q_3}$};
\node[gate,fill=phaseone] at (0.780,-2) {$R_k^{q_3}$};
\draw[wire] (1.840,0)--(1.840,-1);
\node[gate,fill=phasetwo] at (1.840,0) {$P_{2}^{q_3}$};
\node[gate,fill=phasetwo] at (1.840,-1) {$P_{2}^{q_3}$};
\draw[wire] (2.900,0)--(2.900,-2);
\node[gate,fill=phasetwo] at (2.900,0) {$P_{2}^{q_3}$};
\node[gate,fill=phasetwo] at (2.900,-2) {$P_{2}^{q_3}$};
\draw[wire] (3.960,-1)--(3.960,-2);
\node[gate,fill=phasetwo] at (3.960,-1) {$P_{2}^{q_3}$};
\node[gate,fill=phasetwo] at (3.960,-2) {$P_{2}^{q_3}$};
\end{tikzpicture}$}}
\newcommand{\GroupedFourBitRule}{\FitDiagram{$\begin{tikzpicture}[x=1cm,y=.62cm,baseline={([yshift=-.5ex]current bounding box.center)}]
\draw[wire] (0,0)--(1.560,0);
\draw[wire] (0,-1)--(1.560,-1);
\draw[wire] (0,-2)--(1.560,-2);
\draw[wire] (0,-3)--(1.560,-3);
\draw[wire] (0.780,0)--(0.780,-3);
\node[gate,fill=phasefour] at (0.780,0) {$P_{4}^{d_4}$};
\node[gate,fill=phasefour] at (0.780,-1) {$P_{4}^{d_4}$};
\node[gate,fill=phasefour] at (0.780,-2) {$P_{4}^{d_4}$};
\node[gate,fill=phasefour] at (0.780,-3) {$P_{4}^{d_4}$};
\end{tikzpicture}\;=\;\begin{tikzpicture}[x=1cm,y=.62cm,baseline={([yshift=-.5ex]wirecenter)}]
\coordinate (wirecenter) at (0,-1.5);
\draw[wire] (0,0)--(8.8,0);
\draw[wire] (0,-1)--(8.8,-1);
\draw[wire] (0,-2)--(8.8,-2);
\draw[wire] (0,-3)--(8.8,-3);
\node[gate,fill=phaseone] at (.55,0) {$R_k^{q_4}$};
\node[gate,fill=phaseone] at (.55,-1) {$R_k^{q_4}$};
\node[gate,fill=phaseone] at (.55,-2) {$R_k^{q_4}$};
\node[gate,fill=phaseone] at (.55,-3) {$R_k^{q_4}$};
\draw[wire] (2.000,0)--(2.000,-1);
\node[gate,fill=phasetwo,font=\scriptsize] at (2.000,0) {$\mathcal P_{2}[q_4]$};
\draw[wire,fill=phasetwo] (1.640,-0.720)--(2.360,-0.720)--(2.000,-3.280)--cycle;
\draw[wire] (3.600,-1)--(3.600,-2);
\node[gate,fill=phasetwo,font=\scriptsize] at (3.600,-1) {$\mathcal P_{2}[q_4]$};
\draw[wire,fill=phasetwo] (3.240,-1.720)--(3.960,-1.720)--(3.600,-3.280)--cycle;
\draw[wire] (5.000,-2)--(5.000,-3);
\node[gate,fill=phasetwo,font=\small] at (5.000,-2) {$P_{2}^{q_4}$};
\node[gate,fill=phasetwo,font=\small] at (5.000,-3) {$P_{2}^{q_4}$};
\draw[wire] (6.600,0)--(6.600,-1);
\node[gate,fill=phasethree,font=\scriptsize] at (6.600,0) {$\mathcal P_{3}[q_4]$};
\draw[wire,fill=phasethree] (6.240,-0.720)--(6.960,-0.720)--(6.600,-3.280)--cycle;
\draw[wire] (8.200,-1)--(8.200,-3);
\node[gate,fill=phasethree,font=\small] at (8.200,-1) {$P_{3}^{q_4}$};
\node[gate,fill=phasethree,font=\small] at (8.200,-2) {$P_{3}^{q_4}$};
\node[gate,fill=phasethree,font=\small] at (8.200,-3) {$P_{3}^{q_4}$};
\draw[decorate,decoration={brace,mirror,amplitude=3pt}] (0.15,-3.55)--(0.95,-3.55);
\node[font=\scriptsize] at (0.5499999999999999,-4.05) {$\mathcal D_1[q_4]$};
\draw[decorate,decoration={brace,mirror,amplitude=3pt}] (1.5,-3.55)--(5.4,-3.55);
\node[font=\scriptsize] at (3.45,-4.05) {$\mathcal D_2[q_4]$};
\draw[decorate,decoration={brace,mirror,amplitude=3pt}] (6.1,-3.55)--(8.7,-3.55);
\node[font=\scriptsize] at (7.3999999999999995,-4.05) {$\mathcal D_3[q_4]$};
\end{tikzpicture}$}}
\newcommand{\DirectPhaseRule}{\FitDiagram{$\begin{tikzpicture}[x=1cm,y=.62cm,baseline={([yshift=-.5ex]current bounding box.center)}]
\draw[wire] (0,0)--(1.15,0);\draw[wire] (1.95,0)--(10.65,0);
\node[anchor=east,font=\scriptsize] at (-.08,0) {$0$};
\draw[wire] (0,-1)--(1.15,-1);\draw[wire] (1.95,-1)--(10.65,-1);
\node[anchor=east,font=\scriptsize] at (-.08,-1) {$1$};
\draw[wire] (0,-2.6)--(1.15,-2.6);\draw[wire] (1.95,-2.6)--(10.65,-2.6);
\node[anchor=east,font=\scriptsize] at (-.08,-2.6) {$r-2$};
\draw[wire] (0,-3.6)--(1.15,-3.6);\draw[wire] (1.95,-3.6)--(10.65,-3.6);
\node[anchor=east,font=\scriptsize] at (-.08,-3.6) {$r-1$};
\fill[white] (-0.19,-2.0100000000000002) rectangle (-0.10999999999999999,-1.59);
\fill (-0.15,-1.96) circle (0.55pt);
\fill (-0.15,-1.8) circle (0.55pt);
\fill (-0.15,-1.6400000000000001) circle (0.55pt);
\node at (1.55,-1.8) {$=$};
\draw[wire] (0.58,0)--(0.58,-1);
\draw[wire] (0.58,-2.6)--(0.58,-3.6);
\node[gate,fill=phasefour,font=\small] at (0.58,0) {$P_r^{d_r}$};
\node[gate,fill=phasefour,font=\small] at (0.58,-1) {$P_r^{d_r}$};
\node[gate,fill=phasefour,font=\small] at (0.58,-2.6) {$P_r^{d_r}$};
\node[gate,fill=phasefour,font=\small] at (0.58,-3.6) {$P_r^{d_r}$};
\fill[white] (0.5399999999999999,-2.0100000000000002) rectangle (0.62,-1.59);
\fill (0.58,-1.96) circle (0.55pt);
\fill (0.58,-1.8) circle (0.55pt);
\fill (0.58,-1.6400000000000001) circle (0.55pt);
\node[gate,fill=phaseone,font=\small] at (2.35,0) {$R_k^{q_r}$};
\node[gate,fill=phaseone,font=\small] at (2.35,-1) {$R_k^{q_r}$};
\node[gate,fill=phaseone,font=\small] at (2.35,-2.6) {$R_k^{q_r}$};
\node[gate,fill=phaseone,font=\small] at (2.35,-3.6) {$R_k^{q_r}$};
\fill[white] (2.31,-2.0100000000000002) rectangle (2.39,-1.59);
\fill (2.35,-1.96) circle (0.55pt);
\fill (2.35,-1.8) circle (0.55pt);
\fill (2.35,-1.6400000000000001) circle (0.55pt);
\draw[wire] (3.8,0)--(3.8,-.75);
\node[gate,fill=phasetwo,font=\scriptsize] at (3.8,0) {$\mathcal P_2[q_r]$};
\draw[wire,fill=phasetwo] (3.4499999999999997,-.72)--(4.1499999999999995,-.72)--(3.8,-3.87)--cycle;
\node[fill=white,inner sep=2pt,font=\small] at (4.85,0) {$\cdots$};
\node[fill=white,inner sep=2pt,font=\small] at (4.85,-1) {$\cdots$};
\node[fill=white,inner sep=2pt,font=\small] at (4.85,-2.6) {$\cdots$};
\node[fill=white,inner sep=2pt,font=\small] at (4.85,-3.6) {$\cdots$};
\draw[wire] (5.8,-2.6)--(5.8,-3.6);
\node[gate,fill=phasetwo,font=\small] at (5.8,-2.6) {$P_2^{q_r}$};
\node[gate,fill=phasetwo,font=\small] at (5.8,-3.6) {$P_2^{q_r}$};
\node[fill=white,inner sep=2pt,font=\small] at (6.85,0) {$\cdots$};
\node[fill=white,inner sep=2pt,font=\small] at (6.85,-1) {$\cdots$};
\node[fill=white,inner sep=2pt,font=\small] at (6.85,-2.6) {$\cdots$};
\node[fill=white,inner sep=2pt,font=\small] at (6.85,-3.6) {$\cdots$};
\draw[wire] (8.4,0)--(8.4,-.75);
\node[gate,fill=phasefour,font=\scriptsize] at (8.4,0) {$\mathcal P_{r-1}[q_r]$};
\draw[wire,fill=phasefour] (8.05,-.72)--(8.75,-.72)--(8.4,-3.87)--cycle;
\draw[wire] (10.05,-2.6)--(10.05,-3.6);
\node[gate,fill=phasefour,font=\small] at (10.05,-1) {$P_{r-1}^{q_r}$};
\node[gate,fill=phasefour,font=\small] at (10.05,-2.6) {$P_{r-1}^{q_r}$};
\node[gate,fill=phasefour,font=\small] at (10.05,-3.6) {$P_{r-1}^{q_r}$};
\fill[white] (10.010000000000002,-2.0100000000000002) rectangle (10.09,-1.59);
\fill (10.05,-1.96) circle (0.55pt);
\fill (10.05,-1.8) circle (0.55pt);
\fill (10.05,-1.6400000000000001) circle (0.55pt);
\draw[decorate,decoration={brace,mirror,amplitude=3pt}] (2,-4.17)--(2.72,-4.17);
\node[font=\scriptsize] at (2.3600000000000003,-4.67) {$\mathcal D_1[q_r]$};
\draw[decorate,decoration={brace,mirror,amplitude=3pt}] (3.3,-4.17)--(6.25,-4.17);
\node[font=\scriptsize] at (4.775,-4.67) {$\mathcal D_2[q_r]$};
\draw[decorate,decoration={brace,mirror,amplitude=3pt}] (7.85,-4.17)--(10.6,-4.17);
\node[font=\scriptsize] at (9.225,-4.67) {$\mathcal D_{r-1}[q_r]$};
\end{tikzpicture}$}}
\newcommand{\SourceCutoffExample}{\FitDiagram{$\begin{tikzpicture}[x=1cm,y=.62cm,baseline={([yshift=-.5ex]current bounding box.center)}]
\draw[wire] (0,0)--(2.660,0);
\draw[wire] (0,-1)--(2.660,-1);
\draw[wire] (0,-2)--(2.660,-2);
\draw[wire] (0,-3)--(2.660,-3);
\draw[wire] (0.610,0)--(0.610,-1);\fill (0.610,0) circle (1.5pt);
\draw[fill=white] (0.610,-1) circle (3.4pt);\draw (0.490,-1)--(0.730,-1);\draw (0.610,-1.180)--(0.610,-0.820);
\draw[wire] (1.330,-1)--(1.330,-3);
\node[gate,fill=phasethree] at (1.330,-1) {$P_{3}$};
\node[gate,fill=phasethree] at (1.330,-2) {$P_{3}$};
\node[gate,fill=phasethree] at (1.330,-3) {$P_{3}$};
\draw[wire] (2.050,0)--(2.050,-1);\fill (2.050,0) circle (1.5pt);
\draw[fill=white] (2.050,-1) circle (3.4pt);\draw (1.930,-1)--(2.170,-1);\draw (2.050,-1.180)--(2.050,-0.820);
\end{tikzpicture}\;=\;\begin{tikzpicture}[x=1cm,y=.62cm,baseline={([yshift=-.5ex]current bounding box.center)}]
\draw[wire] (0,0)--(8.420,0);
\draw[wire] (0,-1)--(8.420,-1);
\draw[wire] (0,-2)--(8.420,-2);
\draw[wire] (0,-3)--(8.420,-3);
\node[gate,fill=phaseone] at (0.610,0) {$R_k^{5}$};
\node[gate,fill=phaseone] at (0.610,-1) {$R_k^{5}$};
\node[gate,fill=phaseone] at (0.610,-2) {$R_k^{5}$};
\node[gate,fill=phaseone] at (0.610,-3) {$R_k^{5}$};
\draw[wire] (1.330,0)--(1.330,-1);
\node[gate,fill=phasetwo] at (1.330,0) {$P_{2}^{3}$};
\node[gate,fill=phasetwo] at (1.330,-1) {$P_{2}^{3}$};
\draw[wire] (2.050,0)--(2.050,-2);
\node[gate,fill=phasetwo] at (2.050,0) {$P_{2}^{3}$};
\node[gate,fill=phasetwo] at (2.050,-2) {$P_{2}^{3}$};
\draw[wire] (2.770,0)--(2.770,-3);
\node[gate,fill=phasetwo] at (2.770,0) {$P_{2}^{3}$};
\node[gate,fill=phasetwo] at (2.770,-3) {$P_{2}^{3}$};
\draw[wire] (3.490,-1)--(3.490,-2);
\node[gate,fill=phasetwo] at (3.490,-1) {$P_{2}^{3}$};
\node[gate,fill=phasetwo] at (3.490,-2) {$P_{2}^{3}$};
\draw[wire] (4.210,-1)--(4.210,-3);
\node[gate,fill=phasetwo] at (4.210,-1) {$P_{2}^{3}$};
\node[gate,fill=phasetwo] at (4.210,-3) {$P_{2}^{3}$};
\draw[wire] (4.930,-2)--(4.930,-3);
\node[gate,fill=phasetwo] at (4.930,-2) {$P_{2}^{3}$};
\node[gate,fill=phasetwo] at (4.930,-3) {$P_{2}^{3}$};
\draw[wire] (5.650,0)--(5.650,-2);
\node[gate,fill=phasethree] at (5.650,0) {$P_{3}$};
\node[gate,fill=phasethree] at (5.650,-1) {$P_{3}$};
\node[gate,fill=phasethree] at (5.650,-2) {$P_{3}$};
\draw[wire] (6.370,0)--(6.370,-3);
\node[gate,fill=phasethree] at (6.370,0) {$P_{3}$};
\node[gate,fill=phasethree] at (6.370,-1) {$P_{3}$};
\node[gate,fill=phasethree] at (6.370,-3) {$P_{3}$};
\draw[wire] (7.090,0)--(7.090,-3);
\node[gate,fill=phasethree] at (7.090,0) {$P_{3}$};
\node[gate,fill=phasethree] at (7.090,-2) {$P_{3}$};
\node[gate,fill=phasethree] at (7.090,-3) {$P_{3}$};
\draw[wire] (7.810,-1)--(7.810,-3);
\node[gate,fill=phasethree] at (7.810,-1) {$P_{3}$};
\node[gate,fill=phasethree] at (7.810,-2) {$P_{3}$};
\node[gate,fill=phasethree] at (7.810,-3) {$P_{3}$};
\end{tikzpicture}$}}

\newcommand{\FourBitCollections}{\begin{minipage}[t]{.48\linewidth}\centering\FitDiagram{$\begin{tikzpicture}[x=1cm,y=.62cm,baseline={([yshift=-.5ex]current bounding box.center)}]
\draw[wire] (0,0)--(1.6,0);
\draw[wire] (0,-1)--(1.6,-1);
\draw[wire] (0,-2)--(1.6,-2);
\draw[wire] (0,-3)--(1.6,-3);
\draw[wire] (0,-4)--(1.6,-4);
\draw[wire] (0,-5)--(1.6,-5);
\draw[wire] (0.800,0)--(0.800,-3);
\node[gate,fill=phasefour] at (0.800,0) {$\mathcal P_{4}$};
\node[gate,fill=phasefour] at (0.800,-1) {$\mathcal P_{4}$};
\node[gate,fill=phasefour] at (0.800,-2) {$\mathcal P_{4}$};
\draw[wire,fill=phasefour] (0.460,-2.720)--(1.140,-2.720)--(0.880,-5.280)--(0.720,-5.280)--cycle;
\end{tikzpicture}\;:=\;\begin{tikzpicture}[x=1cm,y=.62cm,baseline={([yshift=-.5ex]current bounding box.center)}]
\draw[wire] (0,0)--(3.680,0);
\draw[wire] (0,-1)--(3.680,-1);
\draw[wire] (0,-2)--(3.680,-2);
\draw[wire] (0,-3)--(3.680,-3);
\draw[wire] (0,-4)--(3.680,-4);
\draw[wire] (0,-5)--(3.680,-5);
\draw[wire] (0.780,0)--(0.780,-3);
\node[gate,fill=phasefour] at (0.780,0) {$P_{4}^{e_{0123}}$};
\node[gate,fill=phasefour] at (0.780,-1) {$P_{4}^{e_{0123}}$};
\node[gate,fill=phasefour] at (0.780,-2) {$P_{4}^{e_{0123}}$};
\node[gate,fill=phasefour] at (0.780,-3) {$P_{4}^{e_{0123}}$};
\draw[wire] (1.840,0)--(1.840,-4);
\node[gate,fill=phasefour] at (1.840,0) {$P_{4}^{e_{0124}}$};
\node[gate,fill=phasefour] at (1.840,-1) {$P_{4}^{e_{0124}}$};
\node[gate,fill=phasefour] at (1.840,-2) {$P_{4}^{e_{0124}}$};
\node[gate,fill=phasefour] at (1.840,-4) {$P_{4}^{e_{0124}}$};
\draw[wire] (2.900,0)--(2.900,-5);
\node[gate,fill=phasefour] at (2.900,0) {$P_{4}^{e_{0125}}$};
\node[gate,fill=phasefour] at (2.900,-1) {$P_{4}^{e_{0125}}$};
\node[gate,fill=phasefour] at (2.900,-2) {$P_{4}^{e_{0125}}$};
\node[gate,fill=phasefour] at (2.900,-5) {$P_{4}^{e_{0125}}$};
\end{tikzpicture}$}\end{minipage}\hfill\begin{minipage}[t]{.48\linewidth}\centering\FitDiagram{$\begin{tikzpicture}[x=1cm,y=.62cm,baseline={([yshift=-.5ex]current bounding box.center)}]
\draw[wire] (0,0)--(1.6,0);
\draw[wire] (0,-1)--(1.6,-1);
\draw[wire] (0,-2)--(1.6,-2);
\draw[wire] (0,-3)--(1.6,-3);
\draw[wire] (0,-4)--(1.6,-4);
\draw[wire] (0,-5)--(1.6,-5);
\draw[wire] (0.800,0)--(0.800,-2);
\node[gate,fill=phasefour] at (0.800,0) {$\mathcal P_{4}$};
\node[gate,fill=phasefour] at (0.800,-1) {$\mathcal P_{4}$};
\draw[wire,fill=phasefour] (0.440,-1.720)--(1.160,-1.720)--(0.800,-5.280)--cycle;
\end{tikzpicture}\;:=\;\begin{tikzpicture}[x=1cm,y=.62cm,baseline={([yshift=-.5ex]current bounding box.center)}]
\draw[wire] (0,0)--(4.9,0);
\draw[wire] (0,-1)--(4.9,-1);
\draw[wire] (0,-2)--(4.9,-2);
\draw[wire] (0,-3)--(4.9,-3);
\draw[wire] (0,-4)--(4.9,-4);
\draw[wire] (0,-5)--(4.9,-5);
\draw[wire] (0.900,0)--(0.900,-3);
\node[gate,fill=phasefour] at (0.900,0) {$\mathcal P_{4}$};
\node[gate,fill=phasefour] at (0.900,-1) {$\mathcal P_{4}$};
\node[gate,fill=phasefour] at (0.900,-2) {$\mathcal P_{4}$};
\draw[wire,fill=phasefour] (0.560,-2.720)--(1.240,-2.720)--(0.980,-5.280)--(0.820,-5.280)--cycle;
\draw[wire] (2.450,0)--(2.450,-4);
\node[gate,fill=phasefour] at (2.450,0) {$\mathcal P_{4}$};
\node[gate,fill=phasefour] at (2.450,-1) {$\mathcal P_{4}$};
\node[gate,fill=phasefour] at (2.450,-3) {$\mathcal P_{4}$};
\draw[wire,fill=phasefour] (2.110,-3.720)--(2.790,-3.720)--(2.530,-5.280)--(2.370,-5.280)--cycle;
\draw[wire] (4.000,0)--(4.000,-5);
\node[gate,fill=phasefour,font=\small] at (4.000,0) {$P_{4}^{e_{0145}}$};
\node[gate,fill=phasefour,font=\small] at (4.000,-1) {$P_{4}^{e_{0145}}$};
\node[gate,fill=phasefour,font=\small] at (4.000,-4) {$P_{4}^{e_{0145}}$};
\node[gate,fill=phasefour,font=\small] at (4.000,-5) {$P_{4}^{e_{0145}}$};
\end{tikzpicture}$}\end{minipage}\par\medskip\FitDiagram{$\begin{tikzpicture}[x=1cm,y=.62cm,baseline={([yshift=-.5ex]current bounding box.center)}]
\draw[wire] (0,0)--(1.6,0);
\draw[wire] (0,-1)--(1.6,-1);
\draw[wire] (0,-2)--(1.6,-2);
\draw[wire] (0,-3)--(1.6,-3);
\draw[wire] (0,-4)--(1.6,-4);
\draw[wire] (0,-5)--(1.6,-5);
\draw[wire] (0.800,0)--(0.800,-1);
\node[gate,fill=phasefour] at (0.800,0) {$\mathcal P_{4}$};
\draw[wire,fill=phasefour] (0.440,-0.720)--(1.160,-0.720)--(0.800,-5.280)--cycle;
\end{tikzpicture}\;:=\;\begin{tikzpicture}[x=1cm,y=.62cm,baseline={([yshift=-.5ex]current bounding box.center)}]
\draw[wire] (0,0)--(4.9,0);
\draw[wire] (0,-1)--(4.9,-1);
\draw[wire] (0,-2)--(4.9,-2);
\draw[wire] (0,-3)--(4.9,-3);
\draw[wire] (0,-4)--(4.9,-4);
\draw[wire] (0,-5)--(4.9,-5);
\draw[wire] (0.900,0)--(0.900,-2);
\node[gate,fill=phasefour] at (0.900,0) {$\mathcal P_{4}$};
\node[gate,fill=phasefour] at (0.900,-1) {$\mathcal P_{4}$};
\draw[wire,fill=phasefour] (0.540,-1.720)--(1.260,-1.720)--(0.900,-5.280)--cycle;
\draw[wire] (2.450,0)--(2.450,-3);
\node[gate,fill=phasefour] at (2.450,0) {$\mathcal P_{4}$};
\node[gate,fill=phasefour] at (2.450,-2) {$\mathcal P_{4}$};
\draw[wire,fill=phasefour] (2.090,-2.720)--(2.810,-2.720)--(2.450,-5.280)--cycle;
\draw[wire] (4.000,0)--(4.000,-5);
\node[gate,fill=phasefour,font=\small] at (4.000,0) {$P_{4}^{e_{0345}}$};
\node[gate,fill=phasefour,font=\small] at (4.000,-3) {$P_{4}^{e_{0345}}$};
\node[gate,fill=phasefour,font=\small] at (4.000,-4) {$P_{4}^{e_{0345}}$};
\node[gate,fill=phasefour,font=\small] at (4.000,-5) {$P_{4}^{e_{0345}}$};
\end{tikzpicture}$}}
\newcommand{\FullNormalForm}{\FitDiagram{$\zeta^\alpha\;\begin{tikzpicture}[x=1cm,y=.62cm,baseline={([yshift=-.5ex]wirecenter)}]
\coordinate (wirecenter) at (0,-2.3);
\draw[wire] (0,0)--(13.75,0);
\node[anchor=east,font=\scriptsize] at (-.1,0) {$0$};
\draw[wire] (0,-1)--(13.75,-1);
\node[anchor=east,font=\scriptsize] at (-.1,-1) {$1$};
\draw[wire] (0,-2.3)--(13.75,-2.3);
\node[anchor=east,font=\scriptsize] at (-.1,-2.3) {$n-\kappa$};
\draw[wire] (0,-3.6)--(13.75,-3.6);
\node[anchor=east,font=\scriptsize] at (-.1,-3.6) {$n-2$};
\draw[wire] (0,-4.6)--(13.75,-4.6);
\node[anchor=east,font=\scriptsize] at (-.1,-4.6) {$n-1$};
\fill[white] (-0.19,-1.7999999999999998) rectangle (-0.10999999999999999,-1.5);
\fill (-0.15,-1.75) circle (0.45pt);
\fill (-0.15,-1.65) circle (0.45pt);
\fill (-0.15,-1.5499999999999998) circle (0.45pt);
\fill[white] (-0.19,-3.1) rectangle (-0.10999999999999999,-2.8000000000000003);
\fill (-0.15,-3.0500000000000003) circle (0.45pt);
\fill (-0.15,-2.95) circle (0.45pt);
\fill (-0.15,-2.85) circle (0.45pt);
\node[gate,fill=phaseone,font=\scriptsize] at (0.55,0) {$R_k^{e_{\{0\}}}$};
\node[gate,fill=phaseone,font=\scriptsize] at (0.55,-1) {$R_k^{e_{\{1\}}}$};
\node[gate,fill=phaseone,font=\scriptsize] at (0.55,-2.3) {$R_k^{e_{\{n-\kappa\}}}$};
\node[gate,fill=phaseone,font=\scriptsize] at (0.55,-3.6) {$R_k^{e_{\{n-2\}}}$};
\node[gate,fill=phaseone,font=\scriptsize] at (0.55,-4.6) {$R_k^{e_{\{n-1\}}}$};
\fill[white] (0.51,-1.7999999999999998) rectangle (0.5900000000000001,-1.5);
\fill (0.55,-1.75) circle (0.45pt);
\fill (0.55,-1.65) circle (0.45pt);
\fill (0.55,-1.5499999999999998) circle (0.45pt);
\fill[white] (0.51,-3.1) rectangle (0.5900000000000001,-2.8000000000000003);
\fill (0.55,-3.0500000000000003) circle (0.45pt);
\fill (0.55,-2.95) circle (0.45pt);
\fill (0.55,-2.85) circle (0.45pt);
\draw[wire] (1.65,0)--(1.65,-1);
\node[gate,fill=phasetwo,font=\scriptsize] at (1.65,0) {$\mathcal P_2$};
\draw[wire,fill=phasetwo] (1.29,-0.7)--(2.01,-0.7)--(1.65,-4.8999999999999995)--cycle;
\node[fill=white,inner sep=1.5pt,font=\small] at (2.6,0) {$\cdots$};
\node[fill=white,inner sep=1.5pt,font=\small] at (2.6,-1) {$\cdots$};
\node[fill=white,inner sep=1.5pt,font=\small] at (2.6,-2.3) {$\cdots$};
\node[fill=white,inner sep=1.5pt,font=\small] at (2.6,-3.6) {$\cdots$};
\node[fill=white,inner sep=1.5pt,font=\small] at (2.6,-4.6) {$\cdots$};
\draw[wire] (3.65,-3.6)--(3.65,-4.6);
\node[gate,fill=phasetwo,font=\scriptsize] at (3.65,-3.6) {$P_2^{e_{A_2}}$};
\node[gate,fill=phasetwo,font=\scriptsize] at (3.65,-4.6) {$P_2^{e_{A_2}}$};
\node[fill=white,inner sep=1.5pt,font=\small] at (4.85,0) {$\cdots$};
\node[fill=white,inner sep=1.5pt,font=\small] at (4.85,-1) {$\cdots$};
\node[fill=white,inner sep=1.5pt,font=\small] at (4.85,-2.3) {$\cdots$};
\node[fill=white,inner sep=1.5pt,font=\small] at (4.85,-3.6) {$\cdots$};
\node[fill=white,inner sep=1.5pt,font=\small] at (4.85,-4.6) {$\cdots$};
\draw[wire] (5.95,0)--(5.95,-1);
\node[gate,fill=phasefour,font=\scriptsize] at (5.95,0) {$\mathcal P_{\kappa}$};
\draw[wire,fill=phasefour] (5.59,-0.7)--(6.3100000000000005,-0.7)--(5.95,-4.8999999999999995)--cycle;
\node[fill=white,inner sep=1.5pt,font=\small] at (6.9,0) {$\cdots$};
\node[fill=white,inner sep=1.5pt,font=\small] at (6.9,-1) {$\cdots$};
\node[fill=white,inner sep=1.5pt,font=\small] at (6.9,-2.3) {$\cdots$};
\node[fill=white,inner sep=1.5pt,font=\small] at (6.9,-3.6) {$\cdots$};
\node[fill=white,inner sep=1.5pt,font=\small] at (6.9,-4.6) {$\cdots$};
\draw[wire] (8.05,-3.6)--(8.05,-4.6);
\node[gate,fill=phasefour,font=\scriptsize] at (8.05,-2.3) {$P_{\kappa}^{e_{A_{\kappa}}}$};
\node[gate,fill=phasefour,font=\scriptsize] at (8.05,-3.6) {$P_{\kappa}^{e_{A_{\kappa}}}$};
\node[gate,fill=phasefour,font=\scriptsize] at (8.05,-4.6) {$P_{\kappa}^{e_{A_{\kappa}}}$};
\fill[white] (8.010000000000002,-3.1) rectangle (8.09,-2.8000000000000003);
\fill (8.05,-3.0500000000000003) circle (0.45pt);
\fill (8.05,-2.95) circle (0.45pt);
\fill (8.05,-2.85) circle (0.45pt);
\draw[wire,fill=linear] (9.45,.75)--(9.05,-.35)--(9.85,-.35)--cycle;
\node[font=\scriptsize] at (9.45,-.05) {$\mathcal L_1$};
\draw[wire,fill=linear] (10.3,.3)--(9.9,-1.3)--(10.700000000000001,-1.3)--cycle;
\node[font=\scriptsize] at (10.3,-0.72) {$\mathcal L_2$};
\draw[wire,fill=linear] (11.9,.3)--(11.5,-4.8999999999999995)--(12.3,-4.8999999999999995)--cycle;
\node[font=\scriptsize] at (11.9,-3.312) {$\mathcal L_n$};
\node[fill=white,inner sep=1.5pt,font=\small] at (11.1,0) {$\cdots$};
\node[fill=white,inner sep=1.5pt,font=\small] at (11.1,-1) {$\cdots$};
\node[fill=white,inner sep=1.5pt,font=\small] at (11.1,-2.3) {$\cdots$};
\node[fill=white,inner sep=1.5pt,font=\small] at (11.1,-3.6) {$\cdots$};
\node[fill=white,inner sep=1.5pt,font=\small] at (11.1,-4.6) {$\cdots$};
\node[gate,fill=linear,font=\scriptsize] at (13.1,0) {$X^{b_{0}}$};
\node[gate,fill=linear,font=\scriptsize] at (13.1,-1) {$X^{b_{1}}$};
\node[gate,fill=linear,font=\scriptsize] at (13.1,-2.3) {$X^{b_{n-\kappa}}$};
\node[gate,fill=linear,font=\scriptsize] at (13.1,-3.6) {$X^{b_{n-2}}$};
\node[gate,fill=linear,font=\scriptsize] at (13.1,-4.6) {$X^{b_{n-1}}$};
\fill[white] (13.06,-1.7999999999999998) rectangle (13.139999999999999,-1.5);
\fill (13.1,-1.75) circle (0.45pt);
\fill (13.1,-1.65) circle (0.45pt);
\fill (13.1,-1.5499999999999998) circle (0.45pt);
\fill[white] (13.06,-3.1) rectangle (13.139999999999999,-2.8000000000000003);
\fill (13.1,-3.0500000000000003) circle (0.45pt);
\fill (13.1,-2.95) circle (0.45pt);
\fill (13.1,-2.85) circle (0.45pt);
\draw[decorate,decoration={brace,mirror,amplitude=3pt}] (0.1,-5.25)--(1,-5.25);
\node[font=\scriptsize] at (0.55,-5.75) {$\mathcal D_1$};
\draw[decorate,decoration={brace,mirror,amplitude=3pt}] (1.25,-5.25)--(4.45,-5.25);
\node[font=\scriptsize] at (2.85,-5.75) {$\mathcal D_2$};
\draw[decorate,decoration={brace,mirror,amplitude=3pt}] (5.55,-5.25)--(8.85,-5.25);
\node[font=\scriptsize] at (7.199999999999999,-5.75) {$\mathcal D_{\kappa}$};
\draw[decorate,decoration={brace,mirror,amplitude=3pt}] (9.05,-5.25)--(12.3,-5.25);
\node[font=\scriptsize] at (10.675,-5.75) {$\text{linear ladders}$};
\draw[decorate,decoration={brace,mirror,amplitude=3pt}] (12.65,-5.25)--(13.55,-5.25);
\node[font=\scriptsize] at (13.100000000000001,-5.75) {$X_b$};
\end{tikzpicture}$}}
\newcommand{\ParityTransport}{\begin{minipage}[t]{.48\linewidth}\vspace{0pt}\centering{\small Target outside the selected parity}\par\smallskip \FitDiagram{$\begin{tikzpicture}[x=1cm,y=.62cm,baseline={([yshift=-.5ex]current bounding box.center)}]
\draw[wire,line width=1.4pt] (0,0)--(1.940,0);
\node[anchor=east,font=\scriptsize] at (-.08,0) {$B$};
\draw[wire] (0,-1)--(1.940,-1);
\node[anchor=east,font=\scriptsize] at (-.08,-1) {$i$};
\draw[wire] (0,-2)--(1.940,-2);
\node[anchor=east,font=\scriptsize] at (-.08,-2) {$j$};
\draw[wire] (0.610,-1)--(0.610,-2);\fill (0.610,-1) circle (1.5pt);
\draw[fill=white] (0.610,-2) circle (3.4pt);\draw (0.490,-2)--(0.730,-2);\draw (0.610,-2.180)--(0.610,-1.820);
\draw[wire] (1.330,0)--(1.330,-1);
\node[gate,fill=phasetwo] at (1.330,0) {$P$};
\node[gate,fill=phasetwo] at (1.330,-1) {$P$};
\end{tikzpicture}\;=\;\begin{tikzpicture}[x=1cm,y=.62cm,baseline={([yshift=-.5ex]current bounding box.center)}]
\draw[wire,line width=1.4pt] (0,0)--(1.940,0);
\node[anchor=east,font=\scriptsize] at (-.08,0) {$B$};
\draw[wire] (0,-1)--(1.940,-1);
\node[anchor=east,font=\scriptsize] at (-.08,-1) {$i$};
\draw[wire] (0,-2)--(1.940,-2);
\node[anchor=east,font=\scriptsize] at (-.08,-2) {$j$};
\draw[wire] (0.610,0)--(0.610,-1);
\node[gate,fill=phasetwo] at (0.610,0) {$P$};
\node[gate,fill=phasetwo] at (0.610,-1) {$P$};
\draw[wire] (1.330,-1)--(1.330,-2);\fill (1.330,-1) circle (1.5pt);
\draw[fill=white] (1.330,-2) circle (3.4pt);\draw (1.210,-2)--(1.450,-2);\draw (1.330,-2.180)--(1.330,-1.820);
\end{tikzpicture}$}\end{minipage}\hfill\begin{minipage}[t]{.48\linewidth}\vspace{0pt}\centering{\small Both CNOT ports selected}\par\smallskip \FitDiagram{$\begin{tikzpicture}[x=1cm,y=.62cm,baseline={([yshift=-.5ex]current bounding box.center)}]
\draw[wire,line width=1.4pt] (0,0)--(1.940,0);
\node[anchor=east,font=\scriptsize] at (-.08,0) {$B$};
\draw[wire] (0,-1)--(1.940,-1);
\node[anchor=east,font=\scriptsize] at (-.08,-1) {$i$};
\draw[wire] (0,-2)--(1.940,-2);
\node[anchor=east,font=\scriptsize] at (-.08,-2) {$j$};
\draw[wire] (0.610,-1)--(0.610,-2);\fill (0.610,-1) circle (1.5pt);
\draw[fill=white] (0.610,-2) circle (3.4pt);\draw (0.490,-2)--(0.730,-2);\draw (0.610,-2.180)--(0.610,-1.820);
\draw[wire] (1.330,0)--(1.330,-2);
\node[gate,fill=phasetwo] at (1.330,0) {$P$};
\node[gate,fill=phasetwo] at (1.330,-1) {$P$};
\node[gate,fill=phasetwo] at (1.330,-2) {$P$};
\end{tikzpicture}\;=\;\begin{tikzpicture}[x=1cm,y=.62cm,baseline={([yshift=-.5ex]current bounding box.center)}]
\draw[wire,line width=1.4pt] (0,0)--(1.940,0);
\node[anchor=east,font=\scriptsize] at (-.08,0) {$B$};
\draw[wire] (0,-1)--(1.940,-1);
\node[anchor=east,font=\scriptsize] at (-.08,-1) {$i$};
\draw[wire] (0,-2)--(1.940,-2);
\node[anchor=east,font=\scriptsize] at (-.08,-2) {$j$};
\draw[wire] (0.610,0)--(0.610,-2);
\node[gate,fill=phasetwo] at (0.610,0) {$P$};
\node[gate,fill=phasetwo] at (0.610,-2) {$P$};
\draw[wire] (1.330,-1)--(1.330,-2);\fill (1.330,-1) circle (1.5pt);
\draw[fill=white] (1.330,-2) circle (3.4pt);\draw (1.210,-2)--(1.450,-2);\draw (1.330,-2.180)--(1.330,-1.820);
\end{tikzpicture}$}\end{minipage}\par\medskip\begin{minipage}[t]{.48\linewidth}\vspace{0pt}\centering{\small Only the CNOT target selected}\par\smallskip \FitDiagram{$\begin{tikzpicture}[x=1cm,y=.62cm,baseline={([yshift=-.5ex]current bounding box.center)}]
\draw[wire,line width=1.4pt] (0,0)--(1.940,0);
\node[anchor=east,font=\scriptsize] at (-.08,0) {$B$};
\draw[wire] (0,-1)--(1.940,-1);
\node[anchor=east,font=\scriptsize] at (-.08,-1) {$i$};
\draw[wire] (0,-2)--(1.940,-2);
\node[anchor=east,font=\scriptsize] at (-.08,-2) {$j$};
\draw[wire] (0.610,-1)--(0.610,-2);\fill (0.610,-1) circle (1.5pt);
\draw[fill=white] (0.610,-2) circle (3.4pt);\draw (0.490,-2)--(0.730,-2);\draw (0.610,-2.180)--(0.610,-1.820);
\draw[wire] (1.330,0)--(1.330,-2);
\node[gate,fill=phasetwo] at (1.330,0) {$P$};
\node[gate,fill=phasetwo] at (1.330,-2) {$P$};
\end{tikzpicture}\;=\;\begin{tikzpicture}[x=1cm,y=.62cm,baseline={([yshift=-.5ex]current bounding box.center)}]
\draw[wire,line width=1.4pt] (0,0)--(1.940,0);
\node[anchor=east,font=\scriptsize] at (-.08,0) {$B$};
\draw[wire] (0,-1)--(1.940,-1);
\node[anchor=east,font=\scriptsize] at (-.08,-1) {$i$};
\draw[wire] (0,-2)--(1.940,-2);
\node[anchor=east,font=\scriptsize] at (-.08,-2) {$j$};
\draw[wire] (0.610,0)--(0.610,-2);
\node[gate,fill=phasetwo] at (0.610,0) {$P$};
\node[gate,fill=phasetwo] at (0.610,-1) {$P$};
\node[gate,fill=phasetwo] at (0.610,-2) {$P$};
\draw[wire] (1.330,-1)--(1.330,-2);\fill (1.330,-1) circle (1.5pt);
\draw[fill=white] (1.330,-2) circle (3.4pt);\draw (1.210,-2)--(1.450,-2);\draw (1.330,-2.180)--(1.330,-1.820);
\end{tikzpicture}$}\end{minipage}\hfill\begin{minipage}[t]{.48\linewidth}\vspace{0pt}\centering{\small Complementing a selected bit}\par\smallskip \FitDiagram{$\begin{tikzpicture}[x=1cm,y=.62cm,baseline={([yshift=-.5ex]current bounding box.center)}]
\draw[wire,line width=1.4pt] (0,0)--(1.940,0);
\node[anchor=east,font=\scriptsize] at (-.08,0) {$B$};
\draw[wire] (0,-1)--(1.940,-1);
\node[anchor=east,font=\scriptsize] at (-.08,-1) {$i$};
\node[gate,fill=linear] at (0.610,-1) {$X$};
\draw[wire] (1.330,0)--(1.330,-1);
\node[gate,fill=phasetwo] at (1.330,0) {$P$};
\node[gate,fill=phasetwo] at (1.330,-1) {$P$};
\end{tikzpicture}\;=\;\zeta\,\begin{tikzpicture}[x=1cm,y=.62cm,baseline={([yshift=-.5ex]current bounding box.center)}]
\draw[wire,line width=1.4pt] (0,0)--(1.940,0);
\node[anchor=east,font=\scriptsize] at (-.08,0) {$B$};
\draw[wire] (0,-1)--(1.940,-1);
\node[anchor=east,font=\scriptsize] at (-.08,-1) {$i$};
\draw[wire] (0.610,0)--(0.610,-1);
\node[gate,fill=phasetwo] at (0.610,0) {$P^{-1}$};
\node[gate,fill=phasetwo] at (0.610,-1) {$P^{-1}$};
\node[gate,fill=linear] at (1.330,-1) {$X$};
\end{tikzpicture}$}\end{minipage}}

\newcommand{\WorkedParityExample}{\FitDiagram{$\begin{tikzpicture}[x=1cm,y=.62cm,baseline={([yshift=-.5ex]current bounding box.center)}]
\draw[wire] (0,0)--(2.660,0);
\draw[wire] (0,-1)--(2.660,-1);
\draw[wire] (0,-2)--(2.660,-2);
\draw[wire] (0.610,0)--(0.610,-1);\fill (0.610,0) circle (1.5pt);
\draw[fill=white] (0.610,-1) circle (3.4pt);\draw (0.490,-1)--(0.730,-1);\draw (0.610,-1.180)--(0.610,-0.820);
\draw[wire] (1.330,-1)--(1.330,-2);\fill (1.330,-1) circle (1.5pt);
\draw[fill=white] (1.330,-2) circle (3.4pt);\draw (1.210,-2)--(1.450,-2);\draw (1.330,-2.180)--(1.330,-1.820);
\draw[wire] (2.050,0)--(2.050,-1);\fill (2.050,0) circle (1.5pt);
\draw[fill=white] (2.050,-1) circle (3.4pt);\draw (1.930,-1)--(2.170,-1);\draw (2.050,-1.180)--(2.050,-0.820);
\node[gate,fill=phaseone] at (2.050,-2) {$R_k$};
\end{tikzpicture}\quad\overset{\text{transport}}{=}\quad\begin{tikzpicture}[x=1cm,y=.62cm,baseline={([yshift=-.5ex]current bounding box.center)}]
\draw[wire] (0,0)--(3.380,0);
\draw[wire] (0,-1)--(3.380,-1);
\draw[wire] (0,-2)--(3.380,-2);
\draw[wire] (0.610,0)--(0.610,-2);
\node[gate,fill=phasethree] at (0.610,0) {$P_{3}$};
\node[gate,fill=phasethree] at (0.610,-1) {$P_{3}$};
\node[gate,fill=phasethree] at (0.610,-2) {$P_{3}$};
\draw[wire] (1.330,0)--(1.330,-1);\fill (1.330,0) circle (1.5pt);
\draw[fill=white] (1.330,-1) circle (3.4pt);\draw (1.210,-1)--(1.450,-1);\draw (1.330,-1.180)--(1.330,-0.820);
\draw[wire] (2.050,-1)--(2.050,-2);\fill (2.050,-1) circle (1.5pt);
\draw[fill=white] (2.050,-2) circle (3.4pt);\draw (1.930,-2)--(2.170,-2);\draw (2.050,-2.180)--(2.050,-1.820);
\draw[wire] (2.770,0)--(2.770,-1);\fill (2.770,0) circle (1.5pt);
\draw[fill=white] (2.770,-1) circle (3.4pt);\draw (2.650,-1)--(2.890,-1);\draw (2.770,-1.180)--(2.770,-0.820);
\end{tikzpicture}$}\par\medskip\FitDiagram{$\overset{\text{F}_3\text{ and pair carries}}{=}\quad\begin{tikzpicture}[x=1cm,y=.62cm,baseline={([yshift=-.5ex]current bounding box.center)}]
\draw[wire] (0,0)--(5.540,0);
\draw[wire] (0,-1)--(5.540,-1);
\draw[wire] (0,-2)--(5.540,-2);
\node[gate,fill=phaseone] at (0.610,0) {$R_k^{3}$};
\node[gate,fill=phaseone] at (0.610,-1) {$R_k^{3}$};
\node[gate,fill=phaseone] at (0.610,-2) {$R_k^{3}$};
\draw[wire] (1.330,0)--(1.330,-1);
\node[gate,fill=phasetwo] at (1.330,0) {$P_{2}$};
\node[gate,fill=phasetwo] at (1.330,-1) {$P_{2}$};
\draw[wire] (2.050,0)--(2.050,-2);
\node[gate,fill=phasetwo] at (2.050,0) {$P_{2}$};
\node[gate,fill=phasetwo] at (2.050,-2) {$P_{2}$};
\draw[wire] (2.770,-1)--(2.770,-2);
\node[gate,fill=phasetwo] at (2.770,-1) {$P_{2}$};
\node[gate,fill=phasetwo] at (2.770,-2) {$P_{2}$};
\draw[wire] (3.490,0)--(3.490,-1);\fill (3.490,0) circle (1.5pt);
\draw[fill=white] (3.490,-1) circle (3.4pt);\draw (3.370,-1)--(3.610,-1);\draw (3.490,-1.180)--(3.490,-0.820);
\draw[wire] (4.210,-1)--(4.210,-2);\fill (4.210,-1) circle (1.5pt);
\draw[fill=white] (4.210,-2) circle (3.4pt);\draw (4.090,-2)--(4.330,-2);\draw (4.210,-2.180)--(4.210,-1.820);
\draw[wire] (4.930,0)--(4.930,-1);\fill (4.930,0) circle (1.5pt);
\draw[fill=white] (4.930,-1) circle (3.4pt);\draw (4.810,-1)--(5.050,-1);\draw (4.930,-1.180)--(4.930,-0.820);
\end{tikzpicture}$}}
\newcommand{\GeneralParityDefinition}{\FitDiagram{$\begin{tikzpicture}[x=1cm,y=.62cm,baseline={([yshift=-.5ex]wirecenter)}]
\coordinate (wirecenter) at (0,-1.25);
\draw[wire] (0,0)--(1.3,0);
\node[anchor=east,font=\scriptsize] at (-.1,0) {$a_1$};
\draw[wire] (0,-1.5)--(1.3,-1.5);
\node[anchor=east,font=\scriptsize] at (-.1,-1.5) {$a_{r-1}$};
\draw[wire] (0,-2.5)--(1.3,-2.5);
\node[anchor=east,font=\scriptsize] at (-.1,-2.5) {$a_r$};
\draw[wire] (0.65,0)--(0.65,-1.5);
\draw[wire] (0.65,-1.5)--(0.65,-2.5);
\node[gate,fill=phasefour,font=\small] at (0.65,0) {$P_r$};
\node[gate,fill=phasefour,font=\small] at (0.65,-1.5) {$P_r$};
\node[gate,fill=phasefour,font=\small] at (0.65,-2.5) {$P_r$};
\fill[white] (-0.22,-0.9) rectangle (-0.13999999999999999,-0.6);
\fill (-0.18,-0.85) circle (0.45pt);
\fill (-0.18,-0.75) circle (0.45pt);
\fill (-0.18,-0.65) circle (0.45pt);
\fill[white] (0.61,-0.9) rectangle (0.6900000000000001,-0.6);
\fill (0.65,-0.85) circle (0.45pt);
\fill (0.65,-0.75) circle (0.45pt);
\fill (0.65,-0.65) circle (0.45pt);
\end{tikzpicture}\;:=\;\begin{tikzpicture}[x=1cm,y=.62cm,baseline={([yshift=-.5ex]wirecenter)}]
\coordinate (wirecenter) at (0,-1.25);
\draw[wire] (0,0)--(7.5,0);
\draw[wire] (0,-1.5)--(7.5,-1.5);
\draw[wire] (0,-2.5)--(7.5,-2.5);
\draw[wire] (0.55,0)--(0.55,-2.5);\fill (0.55,0) circle (1.5pt);
\draw[fill=white] (0.55,-2.5) circle (3.4pt);\draw (0.43000000000000005,-2.5)--(0.67,-2.5);\draw (0.55,-2.68)--(0.55,-2.32);
\node[fill=white,inner sep=1.5pt,font=\small] at (1.65,0) {$\cdots$};
\node[fill=white,inner sep=1.5pt,font=\small] at (1.65,-1.5) {$\cdots$};
\node[fill=white,inner sep=1.5pt,font=\small] at (1.65,-2.5) {$\cdots$};
\draw[wire] (2.7,-1.5)--(2.7,-2.5);\fill (2.7,-1.5) circle (1.5pt);
\draw[fill=white] (2.7,-2.5) circle (3.4pt);\draw (2.58,-2.5)--(2.8200000000000003,-2.5);\draw (2.7,-2.68)--(2.7,-2.32);
\node[gate,fill=phaseone,font=\small] at (3.75,-2.5) {$R_k$};
\draw[wire] (4.8,-1.5)--(4.8,-2.5);\fill (4.8,-1.5) circle (1.5pt);
\draw[fill=white] (4.8,-2.5) circle (3.4pt);\draw (4.68,-2.5)--(4.92,-2.5);\draw (4.8,-2.68)--(4.8,-2.32);
\node[fill=white,inner sep=1.5pt,font=\small] at (5.85,0) {$\cdots$};
\node[fill=white,inner sep=1.5pt,font=\small] at (5.85,-1.5) {$\cdots$};
\node[fill=white,inner sep=1.5pt,font=\small] at (5.85,-2.5) {$\cdots$};
\draw[wire] (6.9,0)--(6.9,-2.5);\fill (6.9,0) circle (1.5pt);
\draw[fill=white] (6.9,-2.5) circle (3.4pt);\draw (6.78,-2.5)--(7.0200000000000005,-2.5);\draw (6.9,-2.68)--(6.9,-2.32);
\draw[decorate,decoration={brace,mirror,amplitude=3pt}] (0.2,-3.05)--(3,-3.05);
\node[font=\scriptsize] at (1.6,-3.55) {$\text{compute parity}$};
\draw[decorate,decoration={brace,mirror,amplitude=3pt}] (4.5,-3.05)--(7.2,-3.05);
\node[font=\scriptsize] at (5.85,-3.55) {$\text{uncompute}$};
\end{tikzpicture}$}}
\newcommand{\PairParityExample}{\FitDiagram{$\begin{tikzpicture}[x=1cm,y=.62cm,baseline={([yshift=-.5ex]current bounding box.center)}]
\draw[wire] (0,0)--(1.250,0);
\draw[wire] (0,-1)--(1.250,-1);
\draw[wire] (0.610,0)--(0.610,-1);
\node[gate,fill=phasetwo] at (0.610,0) {$P_{2}$};
\node[gate,fill=phasetwo] at (0.610,-1) {$P_{2}$};
\end{tikzpicture}\;:=\;\begin{tikzpicture}[x=1cm,y=.62cm,baseline={([yshift=-.5ex]current bounding box.center)}]
\draw[wire] (0,0)--(2.660,0);
\draw[wire] (0,-1)--(2.660,-1);
\draw[wire] (0.610,0)--(0.610,-1);\fill (0.610,0) circle (1.5pt);
\draw[fill=white] (0.610,-1) circle (3.4pt);\draw (0.490,-1)--(0.730,-1);\draw (0.610,-1.180)--(0.610,-0.820);
\node[gate,fill=phaseone] at (1.330,-1) {$R_k$};
\draw[wire] (2.050,0)--(2.050,-1);\fill (2.050,0) circle (1.5pt);
\draw[fill=white] (2.050,-1) circle (3.4pt);\draw (1.930,-1)--(2.170,-1);\draw (2.050,-1.180)--(2.050,-0.820);
\end{tikzpicture}$}}
\newcommand{\GeneralSweepDefinition}{$\begin{tikzpicture}[x=1cm,y=.62cm,baseline={([yshift=-.5ex]wirecenter)}]
\coordinate (wirecenter) at (0,-2.6);
\draw[wire] (0,0)--(1.3,0);
\node[anchor=east,font=\scriptsize] at (-.1,0) {$a_1$};
\draw[wire] (0,-1.6)--(1.3,-1.6);
\node[anchor=east,font=\scriptsize] at (-.1,-1.6) {$a_{r-1}$};
\draw[wire] (0,-2.7)--(1.3,-2.7);
\node[anchor=east,font=\scriptsize] at (-.1,-2.7) {$j_1$};
\draw[wire] (0,-3.7)--(1.3,-3.7);
\node[anchor=east,font=\scriptsize] at (-.1,-3.7) {$j_2$};
\draw[wire] (0,-5.2)--(1.3,-5.2);
\node[anchor=east,font=\scriptsize] at (-.1,-5.2) {$j_\ell$};
\draw[wire] (0.65,-1.6)--(0.65,-2.7);
\node[gate,fill=phasefour,font=\scriptsize] at (0.65,0) {$\mathcal P_r$};
\node[gate,fill=phasefour,font=\scriptsize] at (0.65,-1.6) {$\mathcal P_r$};
\draw[wire,fill=phasefour] (0.29000000000000004,-2.4000000000000004)--(1.01,-2.4000000000000004)--(0.74,-5.5)--(0.56,-5.5)--cycle;
\fill[white] (-0.19,-1.01) rectangle (-0.10999999999999999,-0.5900000000000001);
\fill (-0.15,-0.9600000000000001) circle (0.55pt);
\fill (-0.15,-0.8) circle (0.55pt);
\fill (-0.15,-0.64) circle (0.55pt);
\fill[white] (-0.19,-4.6000000000000005) rectangle (-0.10999999999999999,-4.3);
\fill (-0.15,-4.55) circle (0.45pt);
\fill (-0.15,-4.45) circle (0.45pt);
\fill (-0.15,-4.3500000000000005) circle (0.45pt);
\fill[white] (0.61,-1.01) rectangle (0.6900000000000001,-0.5900000000000001);
\fill (0.65,-0.9600000000000001) circle (0.55pt);
\fill (0.65,-0.8) circle (0.55pt);
\fill (0.65,-0.64) circle (0.55pt);
\end{tikzpicture}\;:=\;\begin{tikzpicture}[x=1cm,y=.62cm,baseline={([yshift=-.5ex]wirecenter)}]
\coordinate (wirecenter) at (0.000,-2.6);
\draw[wire] (0.000,0)--(3.300,0);
\draw[wire] (0.000,-1.6)--(3.300,-1.6);
\draw[wire] (0.000,-2.7)--(3.300,-2.7);
\draw[wire] (0.000,-3.7)--(3.300,-3.7);
\draw[wire] (0.000,-5.2)--(3.300,-5.2);
\draw[wire] (0.650,-1.6)--(0.650,-2.7);
\node[gate,fill=phasefour,font=\small] at (0.650,0) {$P_r^{e_{j_1}}$};
\node[gate,fill=phasefour,font=\small] at (0.650,-1.6) {$P_r^{e_{j_1}}$};
\node[gate,fill=phasefour,font=\small] at (0.650,-2.7) {$P_r^{e_{j_1}}$};
\fill[white] (0.610,-1.01) rectangle (0.690,-0.5900000000000001);
\fill (0.650,-0.9600000000000001) circle (0.55pt);
\fill (0.650,-0.8) circle (0.55pt);
\fill (0.650,-0.64) circle (0.55pt);
\draw[wire] (2.650,-1.6)--(2.650,-2.7);
\draw[wire] (2.650,-2.7)--(2.650,-3.7);
\draw[wire] (2.650,-3.7)--(2.650,-5.2);
\node[gate,fill=phasefour,font=\small] at (2.650,0) {$P_r^{e_{j_\ell}}$};
\node[gate,fill=phasefour,font=\small] at (2.650,-1.6) {$P_r^{e_{j_\ell}}$};
\node[gate,fill=phasefour,font=\small] at (2.650,-5.2) {$P_r^{e_{j_\ell}}$};
\fill[white] (2.610,-1.01) rectangle (2.690,-0.5900000000000001);
\fill (2.650,-0.9600000000000001) circle (0.55pt);
\fill (2.650,-0.8) circle (0.55pt);
\fill (2.650,-0.64) circle (0.55pt);
\node[fill=white,inner sep=1.5pt,font=\small] at (1.650,0) {$\cdots$};
\node[fill=white,inner sep=1.5pt,font=\small] at (1.650,-1.6) {$\cdots$};
\node[fill=white,inner sep=1.5pt,font=\small] at (1.650,-2.7) {$\cdots$};
\node[fill=white,inner sep=1.5pt,font=\small] at (1.650,-3.7) {$\cdots$};
\node[fill=white,inner sep=1.5pt,font=\small] at (1.650,-5.2) {$\cdots$};
\end{tikzpicture}$}
\newcommand{\GeneralRecursiveDefinition}{$\begin{tikzpicture}[x=1cm,y=.62cm,baseline={([yshift=-.5ex]wirecenter)}]
\coordinate (wirecenter) at (0,-3.1);
\draw[wire] (0,0)--(1.3,0);
\node[anchor=east,font=\scriptsize] at (-.1,0) {$a_1$};
\draw[wire] (0,-1.6)--(1.3,-1.6);
\node[anchor=east,font=\scriptsize] at (-.1,-1.6) {$a_h$};
\draw[wire] (0,-2.7)--(1.3,-2.7);
\node[anchor=east,font=\scriptsize] at (-.1,-2.7) {$j_1$};
\draw[wire] (0,-3.7)--(1.3,-3.7);
\node[anchor=east,font=\scriptsize] at (-.1,-3.7) {$j_2$};
\draw[wire] (0,-4.7)--(1.3,-4.7);
\node[anchor=east,font=\scriptsize] at (-.1,-4.7) {$j_{\ell-r+h+1}$};
\draw[wire] (0,-6.2)--(1.3,-6.2);
\node[anchor=east,font=\scriptsize] at (-.1,-6.2) {$j_\ell$};
\draw[wire] (0.65,-1.6)--(0.65,-2.7);
\node[gate,fill=phasefour,font=\scriptsize] at (0.65,0) {$\mathcal P_r$};
\node[gate,fill=phasefour,font=\scriptsize] at (0.65,-1.6) {$\mathcal P_r$};
\draw[wire,fill=phasefour] (0.29000000000000004,-2.4000000000000004)--(1.01,-2.4000000000000004)--(0.65,-6.5)--cycle;
\fill[white] (-0.19,-1.01) rectangle (-0.10999999999999999,-0.5900000000000001);
\fill (-0.15,-0.9600000000000001) circle (0.55pt);
\fill (-0.15,-0.8) circle (0.55pt);
\fill (-0.15,-0.64) circle (0.55pt);
\fill[white] (-0.19,-4.3500000000000005) rectangle (-0.10999999999999999,-4.05);
\fill (-0.15,-4.3) circle (0.45pt);
\fill (-0.15,-4.2) circle (0.45pt);
\fill (-0.15,-4.1000000000000005) circle (0.45pt);
\fill[white] (-0.19,-5.6000000000000005) rectangle (-0.10999999999999999,-5.3);
\fill (-0.15,-5.55) circle (0.45pt);
\fill (-0.15,-5.45) circle (0.45pt);
\fill (-0.15,-5.3500000000000005) circle (0.45pt);
\fill[white] (0.61,-1.01) rectangle (0.6900000000000001,-0.5900000000000001);
\fill (0.65,-0.9600000000000001) circle (0.55pt);
\fill (0.65,-0.8) circle (0.55pt);
\fill (0.65,-0.64) circle (0.55pt);
\end{tikzpicture}\;:=\;\begin{tikzpicture}[x=1cm,y=.62cm,baseline={([yshift=-.5ex]wirecenter)}]
\coordinate (wirecenter) at (0.000,-3.1);
\draw[wire] (0.000,0)--(3.300,0);
\draw[wire] (0.000,-1.6)--(3.300,-1.6);
\draw[wire] (0.000,-2.7)--(3.300,-2.7);
\draw[wire] (0.000,-3.7)--(3.300,-3.7);
\draw[wire] (0.000,-4.7)--(3.300,-4.7);
\draw[wire] (0.000,-6.2)--(3.300,-6.2);
\draw[wire] (0.650,-1.6)--(0.650,-2.7);
\draw[wire] (0.650,-2.7)--(0.650,-3.7);
\draw[wire] (0.650,-1.6)--(0.650,-2.7);
\node[gate,fill=phasefour,font=\scriptsize] at (0.650,0) {$\mathcal P_r$};
\node[gate,fill=phasefour,font=\scriptsize] at (0.650,-1.6) {$\mathcal P_r$};
\node[gate,fill=phasefour,font=\scriptsize] at (0.650,-2.7) {$\mathcal P_r$};
\draw[wire,fill=phasefour] (0.290,-3.4000000000000004)--(1.010,-3.4000000000000004)--(0.650,-6.5)--cycle;
\fill[white] (0.610,-1.01) rectangle (0.690,-0.5900000000000001);
\fill (0.650,-0.9600000000000001) circle (0.55pt);
\fill (0.650,-0.8) circle (0.55pt);
\fill (0.650,-0.64) circle (0.55pt);
\node[fill=white,inner sep=1.5pt,font=\small] at (1.650,0) {$\cdots$};
\node[fill=white,inner sep=1.5pt,font=\small] at (1.650,-1.6) {$\cdots$};
\node[fill=white,inner sep=1.5pt,font=\small] at (1.650,-2.7) {$\cdots$};
\node[fill=white,inner sep=1.5pt,font=\small] at (1.650,-3.7) {$\cdots$};
\node[fill=white,inner sep=1.5pt,font=\small] at (1.650,-4.7) {$\cdots$};
\node[fill=white,inner sep=1.5pt,font=\small] at (1.650,-6.2) {$\cdots$};
\draw[wire] (2.650,-1.6)--(2.650,-2.7);
\draw[wire] (2.650,-2.7)--(2.650,-3.7);
\draw[wire] (2.650,-3.7)--(2.650,-4.7);
\node[gate,fill=phasefour,font=\small] at (2.650,0) {$P_r^{e_A}$};
\node[gate,fill=phasefour,font=\small] at (2.650,-1.6) {$P_r^{e_A}$};
\node[gate,fill=phasefour,font=\small] at (2.650,-4.7) {$P_r^{e_A}$};
\node[gate,fill=phasefour,font=\small] at (2.650,-6.2) {$P_r^{e_A}$};
\fill[white] (2.610,-1.01) rectangle (2.690,-0.5900000000000001);
\fill (2.650,-0.9600000000000001) circle (0.55pt);
\fill (2.650,-0.8) circle (0.55pt);
\fill (2.650,-0.64) circle (0.55pt);
\fill[white] (2.610,-5.66) rectangle (2.690,-5.24);
\fill (2.650,-5.61) circle (0.55pt);
\fill (2.650,-5.45) circle (0.55pt);
\fill (2.650,-5.29) circle (0.55pt);
\draw[decorate,decoration={brace,mirror,amplitude=3pt}] (0.150,-6.75)--(1.150,-6.75);
\node[font=\scriptsize] at (0.650,-7.25) {$B\cup\{j_1\}$};
\draw[decorate,decoration={brace,mirror,amplitude=3pt}] (2.150,-6.75)--(3.150,-6.75);
\node[font=\scriptsize] at (2.650,-7.25) {$A$};
\end{tikzpicture}$}
\newcommand{\CompactLayerExample}{\FitDiagram{$\mathcal D_3\;:=\;\begin{tikzpicture}[x=1cm,y=.62cm,baseline={([yshift=-.5ex]current bounding box.center)}]
\draw[wire] (0,0)--(3.35,0);
\draw[wire] (0,-1)--(3.35,-1);
\draw[wire] (0,-2)--(3.35,-2);
\draw[wire] (0,-3)--(3.35,-3);
\draw[wire] (0.900,0)--(0.900,-1);
\node[gate,fill=phasethree] at (0.900,0) {$\mathcal P_{3}$};
\draw[wire,fill=phasethree] (0.540,-0.720)--(1.260,-0.720)--(0.900,-3.280)--cycle;
\draw[wire] (2.450,-1)--(2.450,-3);
\node[gate,fill=phasethree,font=\small] at (2.450,-1) {$P_{3}^{e_{123}}$};
\node[gate,fill=phasethree,font=\small] at (2.450,-2) {$P_{3}^{e_{123}}$};
\node[gate,fill=phasethree,font=\small] at (2.450,-3) {$P_{3}^{e_{123}}$};
\end{tikzpicture}$}}

\title{Minimum Presentations of Dyadic\texorpdfstring{\\}{ }CNOT--Dihedral Operators}
\titlerunning{Minimum Presentations of Dyadic CNOT--Dihedral Operators}
\author{Justin Makary}{Cape Breton University, Sydney, Canada}{}{}{}
\authorrunning{J. Makary}\Copyright{Justin Makary}
\ccsdesc[500]{Theory of computation~Quantum computation theory}
\keywords{Quantum circuits, CNOT-dihedral operators, normal forms, equational theories, minimum presentations}
\begin{document}
\maketitle
\begin{abstract}
We give minimum presentations for two families of quantum operators:
CNOT with the dyadic phase rotation $R_k=\operatorname{diag}(1,e^{2\pi i/2^k})$,
and its extension by $X$ and an exact scalar generator. For every $k\ge2$,
the minimum numbers of equations are $k+4$ and $k+8$, respectively,
with structural wire permutations and no ancillas. Each presentation
is sound and complete on every number of wires.
We construct explicit phase-reduction equations and a uniform circuit
normal form: phases on at most $k$ selected bits precede a canonical
linear circuit and, when present, a final column of bit flips.
We derive the commutation, exponent-reduction and cutoff equations from
the minimum lists and prove existence and uniqueness of normal forms.
Matching lower bounds use phase winding and independent binary and
ternary invariants. At $k=3$, the minima are seven for CNOT+$T$ and
eleven for CNOT-dihedral circuits.
\end{abstract}
\section{Introduction}\label{sec:intro}
A circuit presentation describes a class of quantum operators by generators
and equations. Completeness means that these equations derive every equality
between the generated operators. Once a complete list is known, a second
question arises: how many equations are necessary, even if the entire list
may be replaced?
Fewer rules mean fewer rule choices in rewriting and proof search, while
a minimum presentation determines how many equations each wire count needs.

We answer this question for CNOT circuits with a dyadic phase rotation,
both with and without bit flips. These families include CNOT+$T$ and
CNOT-dihedral circuits. We retain exact global phases and use structural
wire permutations; no proof may introduce an ancilla or discard a wire. We minimize equation count, not equation size.

\begin{theorem}[Minimum presentations]\label{thm:main}
For every $k\ge2$, put $R_k=\operatorname{diag}(1,\zeta)$ and
$\zeta=e^{2\pi i/2^k}$. With structural wire permutations, exact global
phases and no ancillas, the minimum numbers of equations in sound and
complete presentations on these fixed signatures, by displayed arity
and in total, are
\begin{center}
\begin{tabular}{lcccccc}\toprule
Gate signature&0&1&2&3&Each $4\le n\le k+1$&Total\\\midrule
CNOT, $R_k$&0&1&3&2&1&$k+4$\\
CNOT, $X$, $R_k$, $\zeta$&1&3&4&2&1&$k+8$\\\bottomrule
\end{tabular}
\end{center}
Here $\zeta$ is a zero-wire scalar, and the higher-arity range is empty
when $k=2$.
Wire permutations are structural: their naturality and coherence laws
are not counted as equations, and SWAP is not an additional primitive gate.
The circuit lists in Figure~\ref{fig:rules} attain these bounds on every
number of wires. The lower bounds apply to arbitrary sound and complete
lists on these signatures, including lists with different equations.
\end{theorem}

Amy, Chen and Ross outline a higher-precision extension using reductions
to smaller-arity phase circuits, indexed by powers of two dividing the
rotation order~\cite[Section 7]{acr}. We give these reductions as explicit
equations, uniform in precision, and prove completeness for every $k\ge2$
and every wire count. Our second
contribution is the matching minimum equation count: increasing the
precision requires one further equation at one further wire count;
each additionally named lower dyadic rotation costs one unary equation
(Corollary~\ref{cor:mixed}).

At $k=3$, the two minima are seven and eleven. Blake gives an
eleven-equation CNOT-dihedral presentation and proves its
independence~\cite[Figure~7 and Theorem~37(6)]{blake}. Our lower bound shows that eleven is the
minimum cardinality under the same signature and structural conventions.
Independence prevents deleting a rule from a chosen list; the lower bound
here also prevents replacing that list by a shorter one.

We prove completeness by absorbing successive gates into a normal form,
using phase polynomials~\cite{amm,am} for uniqueness.
We do not establish a terminating and confluent rewrite system modulo
the structural laws. For the lower bounds we use
the arity filtration developed for Clifford presentations~\cite{makaryClifford}:
grant all identities on fewer wires, then count the independent
information still required at the next wire count.

Cross et al.~\cite{cross} give algebraic representations and synthesis
for generalized CNOT-dihedral groups, including the degree-dependent
phase coefficients used here. Cui--Gottesman--Krishna~\cite{cgk}
relate polynomial degree and phase precision more broadly in the
diagonal Clifford hierarchy. Lafont's reversible-circuit normal form
supplies our classical component~\cite{lafont}.
Blake gives complete low-degree phase-affine theories in prime
dimension $p$ with $p$th-root phases and leaves finer roots to future
work~\cite{Blake2026prime}. We treat qubits with $2^k$th-root phases
and determine minimum equation counts.
Complete equational theories also cover general unitary circuits~\cite{clementComplete}
and CNOT circuits with computational ancillas~\cite{cockettCnot}.
Cl\'ement--Delorme--Perdrix's phase-arity obstruction gives the same
$k+1$ threshold for circuits with phase angles that are multiples of
$\pi/2^{k-1}$~\cite[Corollary 4.7]{cdp}. We establish this obstruction
within our two signatures and determine the exact count at every arity,
including additional low-arity invariants. Garion--Cross study optimal two-qubit gate counts for
synthesis~\cite{gc}, a distinct problem.

\section{Gates and circuit conventions}\label{sec:conventions}
Fix $k\ge2$, write $m=2^k$, and put $\zeta=e^{2\pi i/m}$. Our gates act by
\[
R_k|x\rangle=\zeta^x|x\rangle,\qquad
X|x\rangle=|x\oplus1\rangle,\qquad
C_{ij}:x_j\longmapsto x_j\oplus x_i.
\]
All other bits are unchanged by $C_{ij}$. Here $\oplus$ is addition
modulo two, whereas phase exponents are computed modulo $m$.
The \emph{linear family} has generators CNOT and $R_k$.
The \emph{affine family} also has $X$ and the zero-wire scalar $\zeta$.
We retain global phases in both families. At $k=2$, $R_k=S$; at $k=3$,
$R_k=T$. We exclude $k=1$ ($R_1=Z$): the square record in Section~\ref{sec:binary-lower} requires even $d_2$, but $d_2=1$.

We use the symmetric circuit conventions of Amy--Chen--Ross~\cite{acr}.
Disjoint gates commute, a disconnected scalar may be placed anywhere,
and structural wire permutations relabel gate placements. Wiring diagrams
with the same permutation are equal. Together with composition and formal
inverses, these are the structural laws of a strict symmetric monoidal
groupoid, and are not counted as presentation equations.
Appendix~\ref{app:positive} proves that both minima also hold without
assuming gate inverses in advance.

An equation is counted once at its displayed number of wires, with all
its legal placements and surrounding circuits included. We fix $k$
before counting: an indexed row contributes one equation for each index
in its stated range. No rule permits controlling an arbitrary equation,
adding an ancilla, discarding a wire, or cancelling a tensor factor.
Consequently an equation on more than $n$ wires cannot occur in a proof
on $n$ wires.

Diagrams run from left to right, with wire zero at the top. Algebraic
products use matrix order: the rightmost factor acts first. We use
semicolons when explicitly listing operations in chronological order.
The notation $R_k^{(i)}$ specifies the wire; an ordinary power repeats
a gate or a whole defined circuit. We write $\sigma_{ij}$ for structural
SWAP. The variable $n$ denotes the total number of wires and $r$ the
number selected by a parity phase.

\section{Defined parity circuits}\label{sec:parity-blocks}
The circuit abbreviations defined here introduce no additional generators
or presentation equations. We mark circuit definitions by \(:=\).

\subsection{One parity circuit on selected wires}
\begin{figure}[htbp]
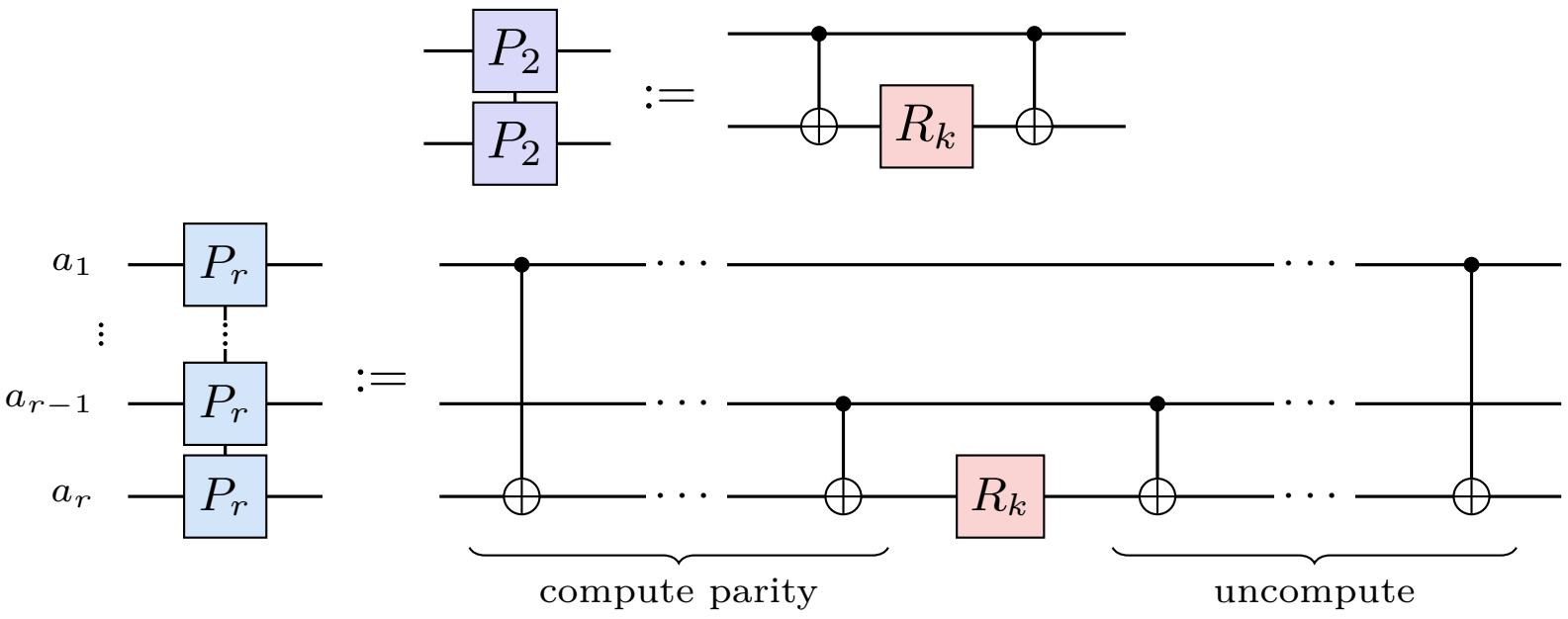
\centering
\PairParityExample
\par\medskip\GeneralParityDefinition
\caption{The pair circuit and the general expansion for \(r\ge3\).
Connected boxes mark the selected ports of one circuit; dots continue
the selected wires and CNOT sequence.}
\label{fig:parity-definition}
\end{figure}

Fix \(r\) selected wires \(a_1<\cdots<a_r\). Apply CNOTs from
\(a_1,\ldots,a_{r-1}\) into \(a_r\), apply \(R_k\) on \(a_r\),
and undo the CNOTs in reverse order. We draw this circuit as \(P_r\).
The one-wire case is \(P_1=R_k\). Figure~\ref{fig:parity-definition}
shows the two-wire case first, followed by the general expansion.

The notation \(P_A\), for \(A=\{a_1,\ldots,a_r\}\), names exactly
the same circuit with its placement specified: \(r\) counts the
selected wires, while \(A\), the \emph{support} of \(P_A\), identifies them. For example,
\(P_{\{0,1,3,4\}}\) is \(P_4\) placed on those four wires, with
wire \(2\) unchanged. Unselected wires always pass through unchanged.
\FloatBarrier
The circuit acts as
\(P_A|x\rangle=\zeta^{\bigoplus_{i\in A}x_i}|x\rangle\),
where the exponent is the parity of the selected input bits.

A plain \(P\) in a diagram with bundled wires denotes the same
construction with an unspecified number of selected wires. At \(k=3\), \(R_3=T\), and
\(P_2,P_3\) are the pair and triple parity circuits of
Amy--Chen--Ross~\cite[Definition 3.2]{acr}.
Before CNOT involutivity is derived, the return path means the formal
inverse. The positive spellings in Figure~\ref{fig:rules} use ordinary
CNOTs throughout; Appendix~\ref{app:positive} justifies this
interpretation in positive syntax.

\subsection{Complete phase layers}\label{sec:uniform-collections}
For \(1\le r\le n\), the complete layer \(\mathcal D_r\) applies
\(P_A^{e_A}\) once for each of the \(\binom nr\) possible selections
\(A\) of \(r\) wires, from left to right in lexicographic order.
Each constituent has its own nonnegative exponent \(e_A\).
No normal-form bound on these exponents is imposed here.
The unary layer \(\mathcal D_1\) is a column of \(R_k\) powers;
\(\mathcal D_r=I\) when \(n<r\).

For the defining relations we also use layers with a prescribed
common exponent. Writing \(\mathcal D_s[q]\) sets every constituent
exponent \(e_A\) to \(q\). The brackets specify the individual powers,
not a power of the whole layer; \(q\) may be any nonnegative integer.

\subsection{Compact drawings}\label{sec:collections}
To draw layers on arbitrarily many wires, we organize this sequence
recursively. A triangle or trapezoid fixes some leading selected wires
and collects all their completions; it is usually only part of a layer.
Fix an increasing list \(B\) of selected wires. Let \(J\) list the
available wires in increasing order, all later than every wire in \(B\).
The collection \(\mathcal P_r(B;J)\)
contains one \(P_A^{e_A}\) for each way of completing \(B\) to an
\(r\)-element set \(A\) using \(J\), in lexicographic order.

\begin{figure}[b]
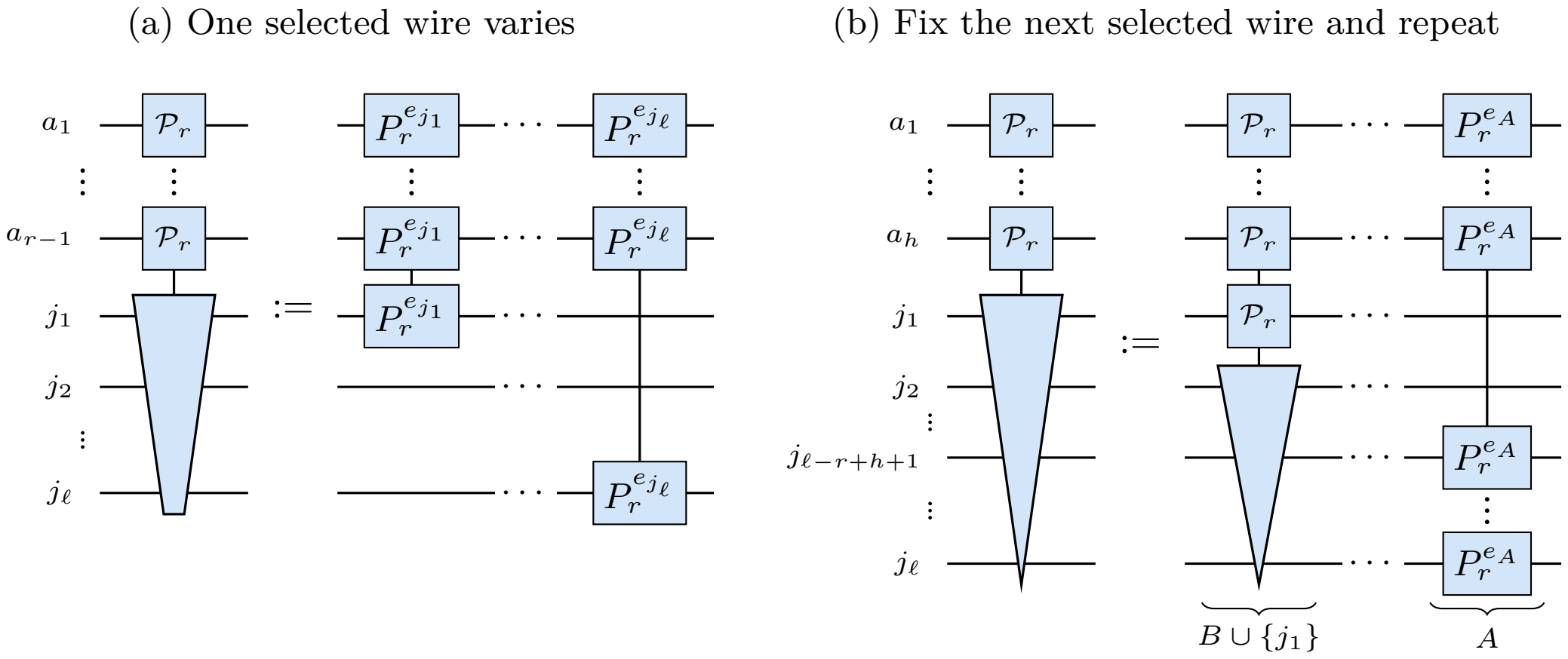
\centering
\begin{minipage}[t]{.48\linewidth}\centering
\parbox[c][2\baselineskip][c]{\linewidth}{\centering\small (a) One selected wire varies}\par\smallskip
\sbox{\diagramBox}{\GeneralSweepDefinition}%
\usebox{\diagramBox}
\end{minipage}\hfill
\begin{minipage}[t]{.50\linewidth}\centering
\parbox[c][2\baselineskip][c]{\linewidth}{\centering\small (b) Fix the next selected wire and repeat}\par\smallskip
\sbox{\diagramBox}{\GeneralRecursiveDefinition}%
\usebox{\diagramBox}
\end{minipage}
\caption{The general sweep and recursive grouping. Labelled ports
are fixed selected wires; the tapered region collects choices among
later wires. In (b), \(B=\{a_1,\ldots,a_h\}\); the final column
selects \(A=B\cup\{j_{\ell-r+h+1},\ldots,j_\ell\}\).
Each completed selection \(A\) keeps its assigned exponent \(e_A\)
throughout the recursion. With one choice remaining,
use the sweep in (a); branches after the final column are empty.
Horizontal dots stand for omitted intermediate columns; vertical dots continue the indicated wires and groups.}
\label{fig:sweeps}
\end{figure}

An elementary \emph{sweep} fixes \(r-1\) selected wires and varies
the last selected wire through \(J=(j_1,\ldots,j_\ell)\).
Figure~\ref{fig:sweeps}(a) defines its circuit expansion; there
\(e_j=e_{B\cup\{j\}}\). For \(r\ge3\) we draw this sweep as a
trapezoid beneath its fixed ports. At \(r=2\) it is the familiar
pair triangle, with one fixed port.

To choose more than one remaining wire, fix the next selected wire
in turn and repeat on the wires after it, as in
Figure~\ref{fig:sweeps}(b). These larger collections are drawn
as triangles beneath their fixed ports. The following recursion
specifies every factor and its order; semicolons mean chronological
composition.
\begin{definition}[Recursive parity collections]\label{def:recursive-parity}
If $|B|=r$, the collection is the single circuit $P_B^{e_B}$.
If $|B|+|J|<r$, it is the identity on the displayed wires.
Otherwise, for $J=(j_1<\cdots<j_\ell)$ and $J_{>j}$ the entries after $j$, put
\[
\mathcal P_r(B;J)=
\mathcal P_r(B\cup\{j_1\};J_{>j_1})\ ;\ \cdots\ ;\
\mathcal P_r(B\cup\{j_\ell\};J_{>j_\ell}).
\]
\end{definition}
In particular,
\(\mathcal D_r=\mathcal P_r(\varnothing;\{0,\ldots,n-1\})\).
The recursion groups this sequence as shown in the drawings.
A collection with only one possible selection is drawn as its
parity circuit. Collections with no possible selection are identity
and are omitted.

For \(r\ge2\), \(\mathcal D_r\) groups into triangles by first selected
wire. Figure~\ref{fig:phase-layers} shows \(\mathcal D_3\) on four wires:
the first triangle contains \(012,013,023\), and the final parity circuit
supplies \(123\). The pair and triple shapes of Amy--Chen--Ross
\cite[Definitions 4.6--4.7]{acr} are the first examples, and
Appendix~\ref{app:parity-examples} traces a four-bit recursive example.

Writing \(\mathcal P_s[q]\) on a shape sets each constituent exponent
to \(q\), as for \(\mathcal D_s[q]\).
Appendix~\ref{app:acr-comparison} works out \(k=3\).
\FloatBarrier

\section{The minimum circuit presentations}\label{sec:lists}
\subsection{Direct phase reductions}\label{sec:phase-reductions}
Let $m=2^k$, $d_r=2^{k-r+1}$, and $q_r=m-d_r$.
For $2\le r\le k+1$, let $A$ be a set of $r$ selected wires.
The phase equation F$_r$ is
\[
P_A^{d_r}=\mathcal D_1[q_r]\ ;\ \cdots\ ;\ \mathcal D_{r-1}[q_r].
\]
Here each layer is taken on the wires of $A$. Together they apply the parity circuit
for every nonempty proper subset of $A$, each with exponent $q_r$,
as drawn in Figure~\ref{fig:rules}.
Appendix~\ref{app:parity-examples} gives small instances.

This equation replaces $d_r$ copies of $P_A$ by parity circuits on
smaller subsets. At $r=k+1$, we have $d_r=1$, so it removes $P_A$
entirely. The separate one-wire equation F$_1$ is $R_k^m=I$.

To check soundness, observe that on any nonzero $r$-bit input,
exactly $2^{r-1}$ nonempty parities equal one. Since
$d_r2^{r-1}=m$ and $q_r\equiv-d_r\pmod m$, both sides apply the
same phase. On the all-zero input, both sides act as the identity.

\subsection{The complete lists and their counts}
\begin{figure}[htbp]
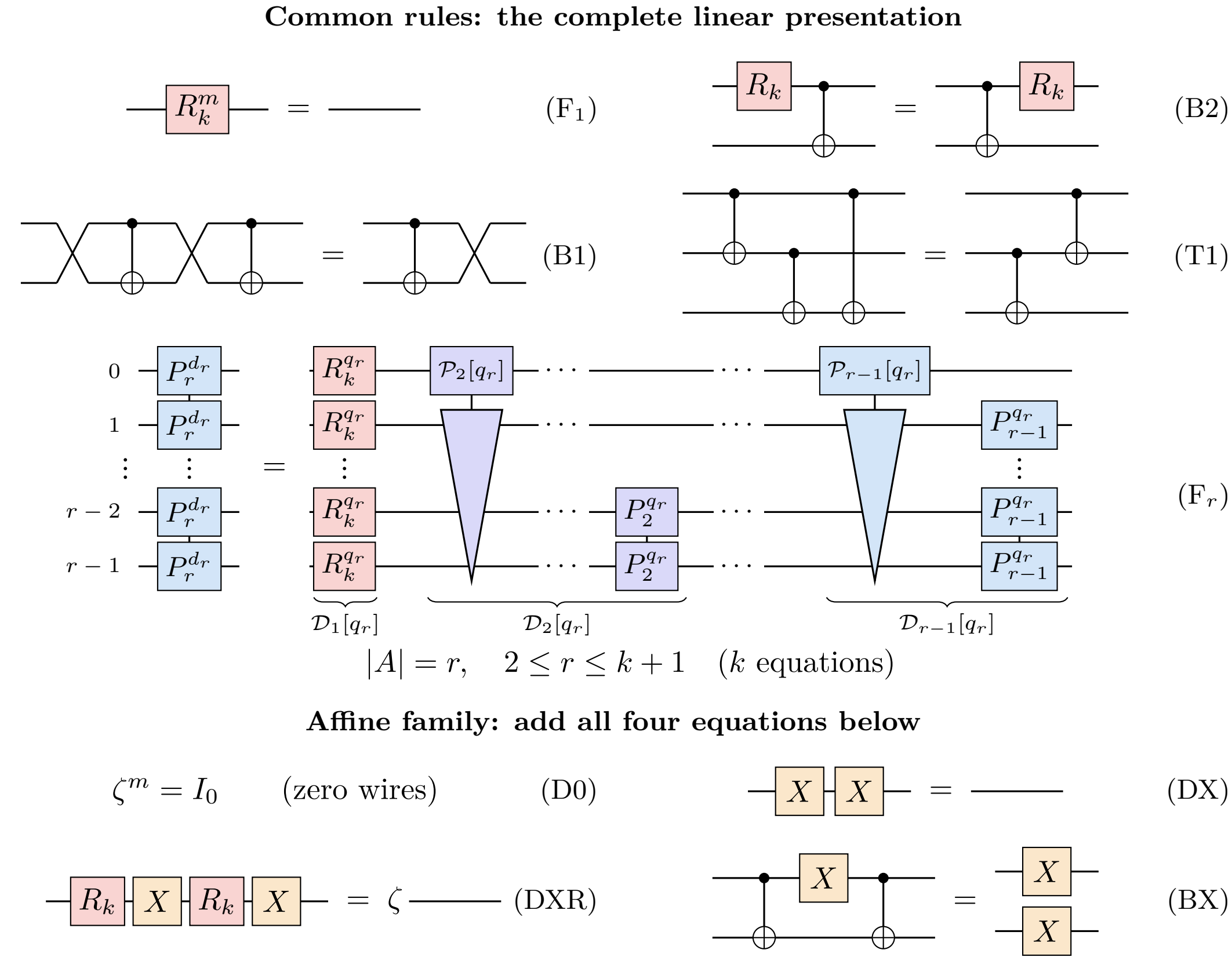
\centering\CompactRotationLists
\caption{The two presentations. The linear family uses the common panel;
the affine family uses both panels. In the phase-family row,
the right side contains the layers $\mathcal D_1[q_r]$ through
$\mathcal D_{r-1}[q_r]$ on $r$ wires. The grouped picture shows
$r\ge4$; Figure~\ref{fig:direct-examples} gives $r=2,3$.
Dots continue the defined collections. All wiring crossings are structural SWAPs.}
\label{fig:rules}
\end{figure}

The common panel of Figure~\ref{fig:rules} is the complete list for the
linear family. The affine family adds the four equations in the second
panel. The row F$_r$ stands for one equation at each $2\le r\le k+1$;
thus the totals are $k+4$ and $k+8$. For fixed $k$ and $r$, every
circuit and exponent in F$_r$ is specified. The counting convention
of Section~\ref{sec:conventions} applies to their primitive expansions.
The equations are sound. For the phase rules this follows from the parity count
above; the remaining equations follow directly from the specified gate
actions on bits and phases. The rest of the paper proves completeness
and then the matching lower bounds.

The minimum concerns the number of equations, not their expanded gate
length. For example, the last phase equation has one $(k+1)$-bit parity on the
left and $2^{k+1}-2$ smaller parity circuits on the right. For each fixed $k$ the presentation is finite; the number of
equations increases with $k$.

At $k=3$, the linear and affine lists have seven and eleven equations.
Classical deductions and phase-power reductions recover all thirteen
equations of Amy--Chen--Ross~\cite[Figure 1]{acr} from the affine list.
Appendix~\ref{app:acr-comparison} gives the correspondence and calculations.

\section{Circuit normal forms}\label{sec:nf}
Normal forms use the collections of Section~\ref{sec:collections} with
bounded parity sizes and exponents, followed by a classical circuit.
Section~\ref{sec:existence} proves existence and uniqueness.

\subsection{The diagonal part}
\begin{samepage}
\begin{definition}[Diagonal normal form]\label{def:diagonal}
Put $\kappa=\min(n,k)$. A diagonal normal form consists, in chronological
order, of $\mathcal D_1;\mathcal D_2;\cdots;\mathcal D_{\kappa}$, where
$0\le e_A<d_{|A|}=2^{k-|A|+1}$.
In the affine family it also has a scalar $\zeta^\alpha$, where
$0\le\alpha<m$. In the linear family the scalar is absent.
\end{definition}
\end{samepage}
When $n\le k$, the definition uses phase sizes $1,\ldots,n$;
when $n\ge k+1$, it uses sizes $1,\ldots,k$ on subsets of all $n$
wires. Empty collections are identity circuits, including at width zero.
Unlike the fixed choices $\mathcal D_s[q_r]$ in F$_r$, each
exponent in a normal form varies independently within its stated range.

Every parity block $P_A$ itself has order $m$. The smaller ranges in
this definition are obtained by replacing excess powers with phases
on smaller subsets, not by asserting that $P_A^{d_{|A|}}=I$.
At $k=3$ the singleton, pair and triple ranges are respectively
$0\!:\!7$, $0\!:\!3$ and $0\!:\!1$, recovering the phase ranges of
Amy--Chen--Ross~\cite[Definition 4.8]{acr}.

\subsection{Stairs, ladders and the classical part}\label{sec:classical-forms}
\begin{figure}[htbp]
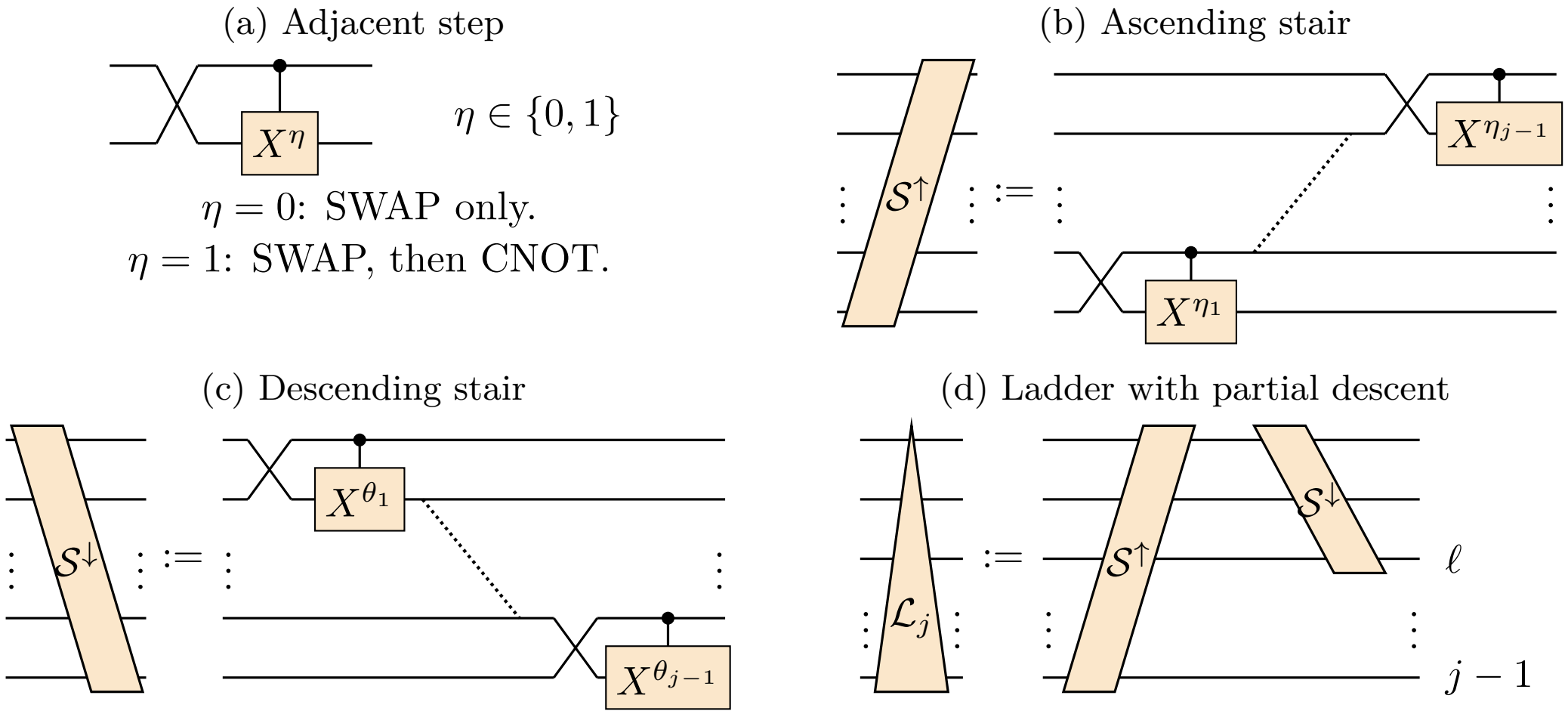
\centering
\CompactClassicalConstruction
\caption{Building the classical normal form. All $\eta_i,\theta_i$ are
independent bits. In (b,c), dots continue the adjacent steps in the
indicated order. In (d), the descent stops at wire $\ell$; lower wires
pass straight through. For $\ell=0$ the descent is identity.}
\label{fig:classical-construction}
\end{figure}

CNOT and wire permutations act by invertible linear maps over $\F_2$;
adding $X$ gates gives affine maps. We recall Lafont's normal forms
in the circuit notation of Amy--Chen--Ross~\cite[Definitions 4.1--4.3]{acr}.
Figure~\ref{fig:classical-construction}(a) shows their building step:
a SWAP followed by an optional CNOT from the upper wire to the lower.
The SWAP remains present when the bit $\eta$ is zero.

\begin{definition}[Stairs]\label{def:stairs}
An \emph{ascending stair} on $j$ wires applies this step to
$(j-2,j-1),(j-3,j-2),\ldots,(0,1)$, with an independent bit at each
step. A \emph{descending stair} visits the pairs in the opposite order,
$(0,1),(1,2),\ldots,(j-2,j-1)$. The only stair on one wire is identity.
\end{definition}
\begin{definition}[Ladders]\label{def:ladders}
A ladder $\mathcal L_j$ is an ascending stair on all $j$ wires,
followed by a descending stair on the first $\ell+1$ wires, where
$0\le\ell\le j-1$. All stair bits are independent. At $\ell=0$ the
descent is empty; the one-wire ladder $\mathcal L_1$ is identity.
\end{definition}
Stopping the descent removes its later steps, including their SWAPs.
Setting a stair bit to zero instead removes only that step's CNOT.

\begin{figure}[htbp]
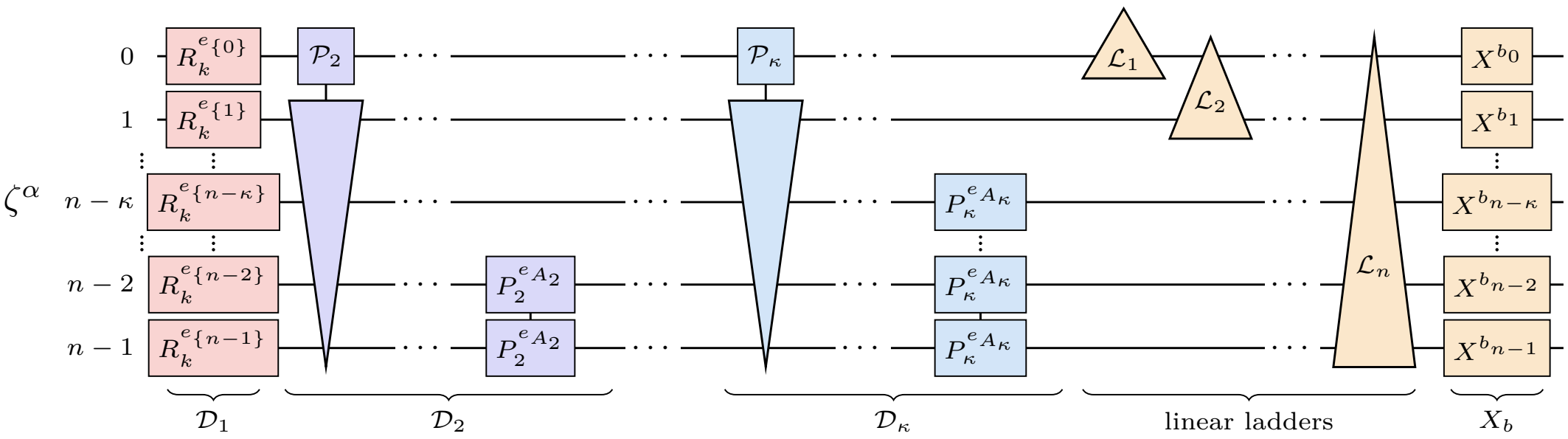
\centering\FullNormalForm
\caption{The general normal form, with \(\kappa=\min(n,k)\).
Layer \(\mathcal D_s\) ends on \(A_s=\{n-s,\ldots,n-1\}\);
dots continue the preceding collections and intermediate layers.
The drawing shows \(3\le\kappa\le n-2\). At smaller widths, retain
only admissible selections; if \(\kappa=n\), \(\mathcal D_{\kappa}\) is a
single parity circuit. For \(\kappa=1,2\), stop after that layer.
The scalar and \(X\) column occur only in the affine family.}
\label{fig:full-normal}
\end{figure}

\begin{definition}[Classical normal forms]\label{def:classical}
A linear normal form on $n$ wires is the chronological sequence
$\mathcal L_1;\cdots;\mathcal L_n$, with $\mathcal L_j$ acting on
the first $j$ wires. An affine normal form appends
$X_b=\bigotimes_{i=0}^{n-1}X^{b_i}$, for independent bits $b_i$.
\end{definition}
The action is $x\mapsto Gx$ in the linear case and $x\mapsto Gx+b$
in the affine case. These classical normal forms exist and are unique~\cite[Theorem~6]{lafont}\cite[Lemma~5.4]{acr};
Section~\ref{sec:derive} derives their required equations from our lists.
Figure~\ref{fig:full-normal} includes this classical sequence.

\subsection{The full normal form}
\begin{definition}[Normal circuit]\label{def:normal}
A normal circuit is a diagonal normal form followed by a linear ladder
normal form, and, in the affine family, a final column $X_b$.
Its chronological structure is
\(\zeta^\alpha;\mathcal D_1;\cdots;\mathcal D_{\kappa};
\mathcal L_1;\cdots;\mathcal L_n;X_b\),
with the scalar and $X_b$ omitted in the linear family.
At width zero only the optional scalar remains.
\end{definition}
\FloatBarrier

\section{The derived normalization equations}\label{sec:catalogue}
The small lists supply the following operations: move a parity phase
through a classical gate, commute phase blocks, and reduce their
exponents and selected-wire counts. We state the whole catalogue here
and derive it in Section~\ref{sec:derive}.

\subsection{Commutation and transport}
\begin{figure}[htbp]
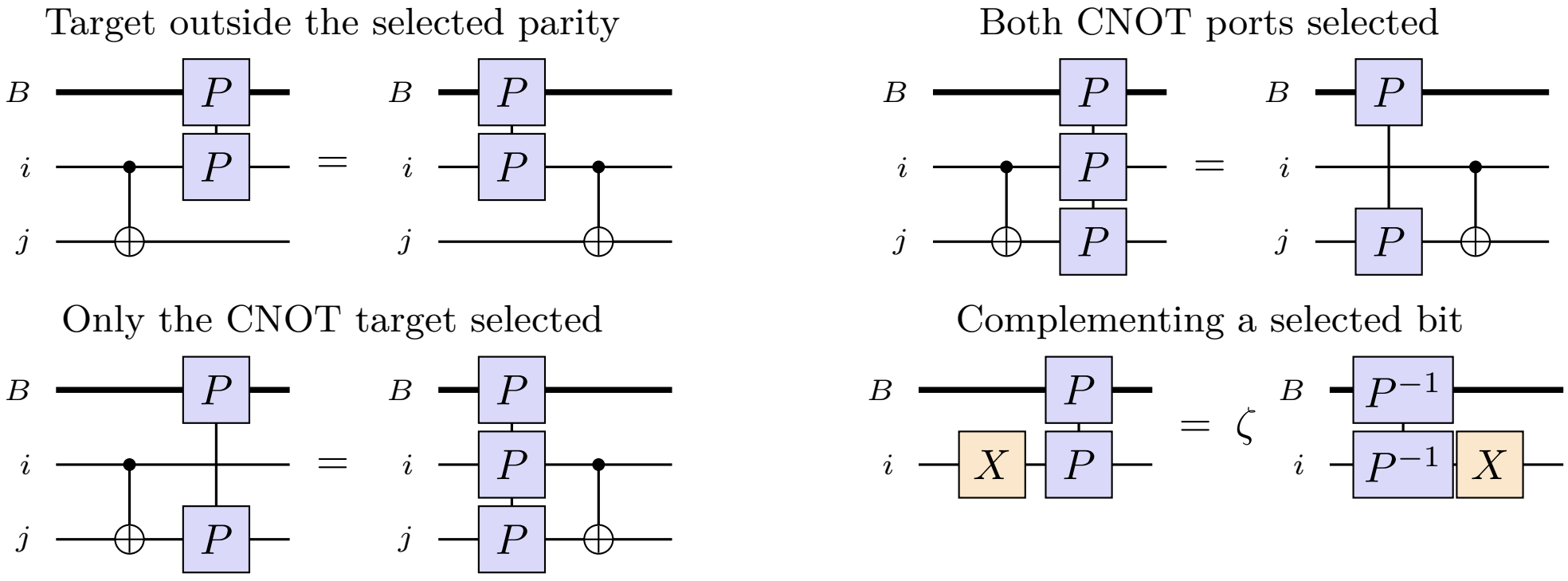
\centering\ParityTransport
\caption{The uniform parity transport rules. A thick wire labelled $B$
denotes the other selected wires, all unchanged; it may be empty.
The CNOT control $i$ and target $j$ are individual wires. Connected $P$ boxes form
one parity circuit. A CNOT missing both selected ports commutes
structurally. The complement rule retains the exact scalar.}
\label{fig:transport}
\end{figure}

For any selected sets $A,B$, the blocks commute: $P_AP_B=P_BP_A$.
Each block is symmetric in its selected ports. Structural permutations
therefore relabel $P_A$ by relabelling $A$. Figure~\ref{fig:transport}
gives the CNOT and $X$ interactions on actual selected ports.

When moving CNOT past a parity phase, the selected set is unchanged
if the target $j$ is not selected. If $j$ is selected, the crossing
adds the control $i$ to the set or removes it if already present.
All other selected wires are unchanged. In the affine family, an $X_i$
commutes with the phase when $i\notin A$; when $i\in A$, it gives
$X_iP_A^eX_i=\zeta^eP_A^{-e}$.
The classical equations are CNOT involutivity, the three-CNOT
expression for SWAP, and the three-wire CNOT equation T1. The affine
extension adds $X_i^2=I$ and the two ways to move an $X$ through CNOT.
They supply the classical normal forms recalled above.

\subsection{Reducing exponents and removing the last layer}
For $|A|=r\le k+1$, the phase equation F$_r$ has the equivalent exponent-reduction form
\[
P_A^{d_r}=
\prod_{\varnothing\ne B\subsetneq A}P_B^{-d_r}.
\tag{Carry}\label{eq:carry}
\]
All these factors commute, so each application of F$_r$ moves $d_r$ copies
of $P_A$ into smaller phases. At $r=1$ the product is empty and the rule
is $R_k^m=I$. At $r=k+1$, $d_r=1$, so $P_A$ is removed entirely. Since $P_B^m=I$, the
negative powers here are the positive powers $q_r=m-d_r$ in
Figure~\ref{fig:rules}.
Appendix~\ref{app:acr-comparison} specializes these reductions to the
pair, triple and four-bit equations of Amy--Chen--Ross.
Lemma~\ref{lem:carry} below proves that every parity phase on more than
$k$ selected wires reduces to phases on at most $k$, using the same wires.

\section{Deriving the catalogue from the small lists}\label{sec:derive}
We first recover the complete classical theory. We then use it to
identify circuits computing the same parity and prove phase commutation.
Finally we relate the direct phase reductions to the all-parities
identities used in normalization and the lower bounds.
The equalities here are derived from the stated equations.

\subsection{The classical equations}
Write $c=C_{01}$, $\sigma=\sigma_{01}$ and $e=c\sigma$. Equation B1
says $e^2=\sigma e\sigma$. Conjugating by $\sigma$ gives $e=e^4$,
so $e^3=I$. Consequently
\[
c^2=e(\sigma e\sigma)=e^3=I,\qquad
c(\sigma c\sigma)c=\sigma.
\]
The second equality follows by writing $(c\sigma)^3=I$ and multiplying
on the right by $\sigma$. Together with T1 these are the linear
equations of Amy--Chen--Ross and Lafont, so their linear ladder theorem
applies on every number of wires~\cite[Lemma 5.4, Remark 5.6]{acr}\cite[Theorem 6]{lafont}.

In the affine family BX gives $cX_0c=X_0X_1$. Conjugating it again
and using $c^2=X_0^2=X_1^2=I$ gives $cX_1c=X_1$.
Structural permutations give all placements, and disjoint $X$ gates
commute. These are precisely the translation equations for the final
$X$ column. D0 supplies scalar order and DXR gives
$X_iR_k^{(i)}X_i=\zeta(R_k^{(i)})^{-1}$.

\subsection{The computation of a parity is unambiguous}
For the proof only, identify $A$ with its indicator vector $a\in\F_2^n$
($a_i=1$ exactly when $i\in A$), so that $a\cdot x$ is the parity of the
selected bits. Write $P_a=P_A$. If a linear circuit $g$ computes
$a\cdot x$ on its first output wire, then $g^{-1}R_k^{(0)}g$ computes,
rotates and uncomputes that parity.

\begin{lemma}[Parity computation and commutation]\label{lem:parity}
Using B1, B2 and T1, any two such computation circuits give the same
$P_a$. Linear conjugation changes $a$ by the corresponding row
substitution, and every two parity phases commute.
\end{lemma}
\begin{proof}
First consider linear maps that leave their first output bit equal
to their first input bit. Their matrices have the form
$\left(\begin{smallmatrix}1&0\\v&B\end{smallmatrix}\right)$.
They are generated by linear gates on the other wires and CNOTs
controlled on the first wire. The former commute with $R_k^{(0)}$
by disjointness; the latter do so by B2. The complete classical theory
allows any circuit for one of these maps to be rewritten using those
generators.

If $g$ and $h$ both compute $a\cdot x$ on their first output wire, put $t=hg^{-1}$.
Then $t$ fixes the first coordinate, so $tR_k^{(0)}=R_k^{(0)}t$ and
$h^{-1}R_k^{(0)}h=g^{-1}t^{-1}R_k^{(0)}tg=g^{-1}R_k^{(0)}g$.
Thus $P_a$ does not depend on $g$.
For a linear circuit $u$ with matrix $U$, $gu$ has first row $aU$, so
$u^{-1}P_a u=P_{aU}$. This row substitution gives the displayed CNOT
transport rules and the symmetry of the selected ports.

For commutation, distinct nonzero binary vectors $a,b$ are linearly
independent, so completing them to a basis gives a linear circuit $g$
on the same $n$ wires computing $a\cdot x$ on wire $0$ and $b\cdot x$
on wire $1$.
Then $P_a=g^{-1}R_k^{(0)}g$, $P_b=g^{-1}R_k^{(1)}g$, and
$P_aP_b=g^{-1}R_k^{(0)}R_k^{(1)}g=g^{-1}R_k^{(1)}R_k^{(0)}g=P_bP_a$
by disjointness. If $a=b$, commutation is immediate.
\end{proof}

For the affine complement rule, move $X_i$ through the chosen linear
computation using the proved translation equations. It flips the parity
output exactly when $i\in A$. An $X$ on another output commutes with
the rotation; an $X$ on the parity output uses DXR. Undo the computation.
This proves the complement rule in Section~\ref{sec:catalogue}.

\subsection{Equivalence with the all-parities equations}
\begin{lemma}[Carry and cutoff]\label{lem:carry}
In the presence of B1, B2, T1 and F$_1$, the direct phase equation F$_r$ is equivalent to the all-parities identity
\[
\left(\prod_{\varnothing\ne B\subseteq A}P_B\right)^{d_r}=I
\qquad (|A|=r,\ 2\le r\le k+1).
\]
Both forms imply \eqref{eq:carry}. Using $\mathrm{F}_{k+1}$, every parity phase on more
than $k$ selected wires can be rewritten as a product of phases on at
most $k$ selected wires.
\end{lemma}
\begin{proof}
First, F$_1$ and the compute--rotate--uncompute definition give
$P_B^m=I$ for every nonempty $B$, without any higher-arity phase
equation. Lemma~\ref{lem:parity} independently proves that these
circuits commute. Write
$W_A=\prod_{\varnothing\ne B\subseteq A}P_B$; Appendix~\ref{sec:blocks}
draws this auxiliary circuit explicitly. Then
\[
W_A^{d_r}
 =P_A^{d_r}\prod_{\varnothing\ne B\subsetneq A}P_B^{d_r}.
\]
Substituting the direct rule replaces the full-support factor by
$\prod_{B\subsetneq A,\ B\ne\varnothing}P_B^{m-d_r}$.
Each proper-subset exponent then becomes $m$, so F$_1$ cancels every
factor and gives $W_A^{d_r}=I$.
Conversely, starting from $W_A^{d_r}=I$, multiply by the inverse
of each proper-subset factor. This gives \eqref{eq:carry}; replacing
$P_B^{-d_r}$ by $P_B^{m-d_r}$ recovers the positive direct rule.
These reversible steps use only the already established commutation
and order equations.

Now let $|A|=r>k$. Partition $A$ into $k+1$ nonempty disjoint sets
$A_1,\ldots,A_{k+1}$. Their indicator vectors are independent, so a
linear circuit on the existing wires computes these $k+1$ parities
on $k+1$ outputs. At size $k+1$, $d_{k+1}=1$. Conjugating the
all-parities identity by that circuit and applying Lemma~\ref{lem:parity} gives
\[
\prod_{\varnothing\ne J\subseteq\{1,\ldots,k+1\}}
 P_{\bigcup_{j\in J}A_j}=I.
\]
The factor with $J=\{1,\ldots,k+1\}$ is $P_A$; every other factor
has support strictly contained in $A$. Multiplying by their inverses
writes $P_A$ as a product of phases on smaller supports.
Induction on $|A|$ removes all sizes above $k$.
\end{proof}

The catalogue therefore follows from the displayed minimum lists.

\section{Existence, uniqueness and completeness}\label{sec:existence}
\begin{lemma}[Collecting a diagonal circuit]\label{lem:collect}
Every product of parity phases and allowed scalars can be rewritten
to a diagonal normal form.
\end{lemma}
\begin{proof}
Lemma~\ref{lem:carry} first removes supports larger than $k$. Commute
and collect equal supports. For each size $r$, starting at
$\min(n,k)$ and proceeding downwards, apply \eqref{eq:carry} or its
inverse until each exponent satisfies $0\le e_A<d_r$. Each application
changes $e_A$ by $\pm d_r$ and replaces the excess by phases $P_B$
with $\varnothing\ne B\subsetneq A$, which have smaller support and
cannot disturb the layers already processed. At size one use $R_k^m=I$.
Reduce the optional scalar by D0 and arrange the retained factors as
$\mathcal D_1;\ldots;\mathcal D_\kappa$, each layer in lexicographic order.
Each exponent reduction takes finitely many applications of \eqref{eq:carry},
introducing factors only on smaller supports. Processing the finitely
many sizes downwards therefore terminates, even if gate count increases.
\end{proof}

\begin{lemma}[Absorbing one gate]\label{lem:dirty}
A normal circuit followed by any allowed generator can be rewritten
to a normal circuit on the same wires.
\end{lemma}
\begin{proof}
Write the normal circuit as
$\zeta^\alpha;\mathcal D_1;\ldots;\mathcal D_\kappa;L;X_b$,
where $L=\mathcal L_1;\ldots;\mathcal L_n$ has matrix $G$ and
$b=(b_0,\ldots,b_{n-1})\in\F_2^n$. An appended scalar $\zeta^s$
raises $\alpha$ by $s$, reduced modulo $m$ by D0, and an appended
$X_i$ merges into $X_b$, flipping $b_i$ (using DX if $b_i=1$).
For an appended CNOT or structural permutation $u$ with matrix $U$,
the classical equations give $(X_b;u)=(u;X_{Ub})$.
The ladder theorem then normalizes $L;u$.

For an appended $R_k^{(i)}$, put $e=1$ if $b_i=0$, and $e=m-1$
if $b_i=1$. Commutation, DXR and F$_1$ give
$(X_b;R_k^{(i)})=(\zeta^{b_i};(R_k^{(i)})^e;X_b)$.
Lemma~\ref{lem:parity} then gives
$(L;(R_k^{(i)})^e)=(P_a^e;L)$, where $a$ is row $i$ of $G$.
Add $b_i$ to $\alpha$, reducing modulo $m$, and use
Lemma~\ref{lem:collect} to collect $P_a^e$ into
$\mathcal D_1;\ldots;\mathcal D_\kappa$.
In the linear family the translation and scalar steps are absent.
\end{proof}

The empty circuit is normal. Induction on the number of generators,
using Lemma~\ref{lem:dirty}, therefore proves that every circuit has
a normal form. Formal inverses cause no extra case: the derived
orders replace them by positive powers.

Appendix~\ref{app:worked-normalization} gives a complete worked normalization
at $k=2$ (Figure~\ref{fig:worked}).

\begin{lemma}[Uniqueness]\label{lem:unique}
Distinct normal circuits represent distinct operators.
\end{lemma}
\begin{proof}
On an input bit vector $x\in\F_2^n$, the action is
\[
|x\rangle\longmapsto\zeta^{p(x)}|Gx+b\rangle,\qquad
p(x)=\alpha+\sum_{1\le|A|\le\min(n,k)}e_A\bigoplus_{i\in A}x_i.
\]
In the linear family the translation column and scalar factor are absent:
$b=(0,\ldots,0)$ and $\alpha=0$. The basis-state permutation determines $G$ and
$b$, hence the unique classical ladder circuit and translation column. It remains to
recover the exponents $e_A$; evaluating at the all-zero input already gives
$\alpha$ modulo $m$.

Expanding each parity by the integer identity~\cite[Eq.~(5)]{cross}
\[
\bigoplus_{i\in A}x_i=\sum_{\varnothing\ne B\subseteq A}(-2)^{|B|-1}\prod_{i\in B}x_i
\]
writes the phase as a multilinear polynomial
$p(x)=\alpha+\sum_{B\ne\varnothing}\lambda_B\prod_{i\in B}x_i$, where
$\lambda_B=(-2)^{|B|-1}\sum_{A\supseteq B}e_A$ and $A$ ranges over the sets in
the normal form. The operator determines these coefficients modulo $m$: on the
input with ones exactly on a set $C$ of wires, $p$ takes the value
$\alpha+\sum_{\varnothing\ne B\subseteq C}\lambda_B$, which gives $\lambda_C$
once every $\lambda_B$ with $B\subsetneq C$ is known.

Now suppose two normal forms give the same operator. If their exponents differ,
choose a set $A$ of largest size $r$ with $e_A\ne e'_A$.
No larger set contributes a difference, so
$\lambda_A-\lambda'_A=(-2)^{r-1}(e_A-e'_A)\equiv0\pmod{2^k}$. Hence $d_r$
divides $e_A-e'_A$. Both exponents lie in $[0,d_r)$, so they are equal, a
contradiction.
\end{proof}

The cutoff is specific to dyadic phases: $(-2)^{r-1}\equiv0\pmod{2^k}$
for $r>k$, and every parity phase reduces to phases on at most $k$
selected wires. At odd orders, larger supports remain
necessary~\cite[Sections V-B--V-C]{am}.

\begin{theorem}[Completeness]\label{thm:complete}
The common list in Figure~\ref{fig:rules} is sound and complete for
the linear family; both panels together are sound and complete for
the affine family, for every $k\ge2$ and every number of wires.
\end{theorem}
\begin{proof}
The small lists derive the normalization catalogue. Every circuit
therefore rewrites to a normal form using those lists. Equal operators
have the same normal form by Lemma~\ref{lem:unique}; joining their two
derivations proves the required circuit equality. Soundness was checked
from the gate actions in Section~\ref{sec:lists}.
\end{proof}

\section{Lower bounds and minimum counts}\label{sec:lower}

The upper bound is now proved: the displayed equations suffice.
For the lower bound, we use the arity filtration for circuit
presentations~\cite[Section 4]{makaryClifford}. At $n$ wires, grant
every true equation on fewer wires and count the independent information
still required.

Let $F_n^{\mathrm{syn}}$ be the formal width-$n$ circuit group modulo
structural laws and let $G_n$ be the group of operators generated by those circuits.
Evaluation replaces each gate by its operator and is a surjective group
homomorphism. An equation $U=V$ has relator $UV^{-1}$. Applying it
inside a sequential context contributes a conjugate, since
$(aUb)(aVb)^{-1}=a(UV^{-1})a^{-1}$. Its consequences are products
of conjugates and inverses of legally placed relators; these form
their \emph{normal closure}. Indeed, a derivation $V_0,\ldots,V_\ell$
gives $V_0V_\ell^{-1}=(V_0V_1^{-1})\cdots(V_{\ell-1}V_\ell^{-1})$,
with each factor a conjugate of a placed relator or its inverse.
Conversely, each such factor rewrites to the identity in its context,
and the rewrites compose.

Let $N_{<n}$ be the normal closure of all placed relators of true
equations on fewer wires, and put
\[
 A_n=F_n^{\mathrm{syn}}/N_{<n},\qquad K_n=\ker(A_n\longrightarrow G_n).
\]
In $A_n$, all smaller-wire equations already hold. Evaluation is still well defined because
all imposed equations are sound. The kernel $K_n$ consists of the
classes that evaluate to the identity operator. The equations on
exactly $n$ wires must make every such class equal to the identity:
their relators must normally generate $K_n$. Larger-wire equations cannot act at width $n$.

We assign identity words \emph{records} of bits. Multiplication adds
these records modulo two, and conjugation leaves them unchanged. Thus
one equation and all its contextual applications contribute at most
one vector. A zero record
need not imply derivability.

\begin{lemma}[One equation contributes at most one independent record; {\cite[Lemma~5.1]{makaryClifford}}]\label{lem:lower}
Suppose $q:K_n\to\F_2^d$ is a surjective homomorphism satisfying
$q(awa^{-1})=q(w)$ for $a\in A_n$ and $w\in K_n$.
Every sound and complete presentation has at least $d$ equations of arity $n$.
\end{lemma}
\begin{proof}
If a complete list supplies $M$ relators at width $n$, every element
of $K_n$ is a product of their conjugates and inverses. Its record
therefore lies in the span of those $M$ records. Surjectivity means
that the records fill $\F_2^d$, so $M\ge d$.
\end{proof}

The records below count phase winding, bit flips and orientations of
auxiliary geometric figures. For each record we check that all
smaller-wire equations preserve it, and give identity words with
independent records. The bounds at different wire counts add, because
an equation has one fixed displayed arity.

For a circuit word representing $w\in K_n$, use signed gate counts:
a formal inverse contributes $-1$. Write $t,x,c$ for the counts of
$R_k,X,\mathrm{CNOT}$, and $\phi$ for the explicit scalar exponent
written in the word. The whole word represents the identity operator,
but its written scalar exponent need not be zero. Let $\tau$ count
structural SWAPs modulo two in the word.
In the linear family set $x=\phi=0$.
Put $N=2\phi+t$ and $d_n=2^{k-n+1}$ for $1\le n\le k+1$.

\subsection{Winding at every phase-sensitive arity}
At $n=k+1$, Lemma~\ref{lem:winding} below gives the phase-winding
obstruction behind Cl\'ement--Delorme--Perdrix's result that an equation
on $k+1$ wires is necessary~\cite[Corollary 4.7]{cdp}.
Their larger circuit language does not itself establish this for our
restricted signatures; the following argument proves it here and
supplies a record at each smaller phase-sensitive arity.
\begin{lemma}[Divided phase winding]\label{lem:winding}
Every $n$-wire word evaluating to $I$ satisfies $d_n\mid N$ for $n\le k+1$.
The map $b_n=N/d_n\pmod2$ is well defined on $K_n$, additive and
invariant under conjugation by $A_n$.
\end{lemma}
\begin{proof}
Each circuit permutes the computational basis states and attaches a
phase to each input. Let $\mu(U)$ be the product of those phases,
equivalently the product of the nonzero entries of its matrix.
Composition only reorders the phases being multiplied, so
$\mu(UV)=\mu(U)\mu(V)$.

On $n$ wires, $R_k$ contributes $\zeta$ on half the $2^n$ inputs,
whereas the scalar $\zeta$ contributes it on every input. CNOT, $X$
and structural permutations attach no phases. The total exponent is
therefore $2^{n-1}t+2^n\phi=2^{n-1}N$, explaining the weight two
on $\phi$. An identity has $\mu(U)=1$, so
$2^{n-1}N=0\pmod{2^k}$ and hence $d_n\mid N$.

The relator $UV^{-1}$ of a true equation on $1\le j<n$ wires is a
$j$-wire word evaluating to $I$, so the argument above at width $j$
gives $d_j\mid N(UV^{-1})$. Since $d_j=2^{n-j}d_n$, applying the
equation changes $N/d_n$ by an even integer.
A scalar equation changes $\phi$ by a multiple of $m$, hence $N$
by a multiple of $2^{k+1}$, again leaving this parity unchanged.
Placing a word on selected wires does not change its gate counts,
and disjoint interchange and wire relabelling preserve them.
Signed counts add under composition; the counts from a conjugating
word and its inverse cancel. Thus $b_n$ is a well-defined additive
record on $K_n$ and is unchanged by conjugation.
\end{proof}

\begin{figure}[htbp]\centering
\begin{tikzpicture}[font=\small,>=Stealth]
\foreach \den/\pos/\arity in {16/0/1,8/2.65/2,4/5.3/3,2/7.95/4,1/10.6/5}{
 \begin{scope}[shift={(\pos,0)}]
 \node at (0,1.2) {$n=\arity$};
 \draw[gray] (0,0) circle (.46);
 \pgfmathtruncatemacro{\last}{\den-1}
 \foreach \j in {0,...,\last}{\draw[gray] ({360*\j/\den}:.41)--({360*\j/\den}:.51);}
 \draw[->,blue!65!black,thick] (0:.68) arc[start angle=0,end angle={360/\den},radius=.68];
 \fill (0:.46) circle (1.3pt);
 \node at (0,-.95) {$d_n=\den$};
 \end{scope}}
 \node[align=center,text width=12cm] at (5.3,-1.8)
 {$R^{16}$: one wire, $16/16=1$ turn; two wires, $16/8=2$ turns.\\
 A smaller-wire true equation becomes invisible to the next winding parity.};
\end{tikzpicture}
\caption{Phase winding for $k=4$. Each $R$ advances one unit of $N$;
each primitive scalar advances two. The bit records the parity of whole turns.}
\label{fig:winding}
\end{figure}
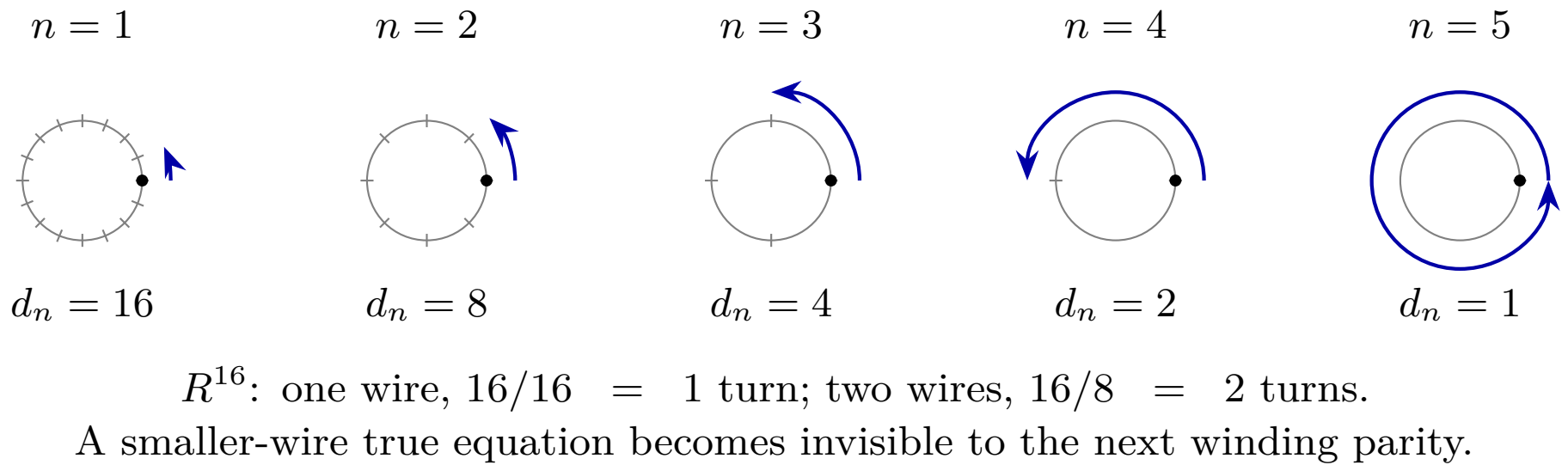

Since $\mu(U)=\zeta^{2^{n-1}N}$, a word evaluating to $I$ moves the
clock of Figure~\ref{fig:winding} through $N/d_n$ full turns, and $b_n$
records their parity.
Let $W_n=W_{\{0,\ldots,n-1\}}$ be the all-parities circuit of Section~7.3;
the phase calculation in Appendix~\ref{sec:blocks} shows that $W_n^{d_n}$
evaluates to $I$. Each of the $2^n-1$ parities in $W_n$ contains one
$R_k$, so $W_n^{d_n}$ has $N=t=d_n(2^n-1)$ and
$b_n(W_n^{d_n})=2^n-1\equiv1\pmod2$.
At $n=k+1$, $d_n=1$ and $b_n$ is the parity of $N$ itself: every smaller
identity has even $N$, while $W_{k+1}=I$ has $t=2^{k+1}-1$.

\subsection{Scalar and unary obstructions}
In the affine family, $A_0$ consists of formal scalar powers, so
$A_0\cong\Z$, and exactly the multiples of $m$ evaluate to $I$.
Thus $K_0=m\Z$ is nontrivial, and at least one scalar equation is needed.
Now consider $w\in K_1$. A one-wire word evaluating to $I$ flips its bit
an even number of times, so $x$ is even, and $m=d_1$ divides $N$ by
Lemma~\ref{lem:winding}. The record
\[
 K_1\longrightarrow\F_2^3,\qquad
 w\longmapsto\left(x/2,\,N/m,\,\phi\right)\pmod2
\]
is built from additive signed counts, so it is additive and
conjugation-invariant. Its middle coordinate is the winding bit $b_1$. The only smaller-wire equations are scalar equations, which change
$\phi$ by $qm$ for some integer $q$. They therefore change $N/m$ by $2q$,
and, since $m$ is even, leave $\phi\bmod2$ unchanged.
The relators of DX, F$_1$ and DXR have images $(1,0,0)$, $(0,1,0)$ and
$(1,0,1)$, so Lemma~\ref{lem:lower} requires at least three unary equations.
In the linear family $A_1$ is infinite cyclic, generated by $R_k$, with
$K_1=m\Z$, and $b_1(R_k^m)=1$ gives its single unary lower bound.

\subsection{A square supplies the extra binary direction}\label{sec:binary-lower}
At width two, $x\pmod2$, $c\pmod2$ and $b_2$ give additive,
conjugation-invariant records on $K_2$. Smaller-wire equations preserve
$x$ and $c$ mod~$2$: unary identity words flip their bit evenly and
contain no CNOTs, and scalar words contain neither gate.
Lemma~\ref{lem:winding} gives the same for $b_2$.

B2's relator is a commutator: all its signed counts vanish.
To detect it, use a non-abelian gate assignment on an auxiliary square (Figure~\ref{fig:square}). Represent
the rotations on the two wires by reflections in perpendicular axes, and
CNOT and SWAP by the reflection exchanging those axes. The square is a
bookkeeping model, not an extra qubit: its vertices are not basis states,
and the assigned matrices are not the gates' quantum matrices.
Send $X_i,\zeta$ to $I$, and
\[
 R_k^{(0)}\mapsto M_0=\operatorname{diag}(-1,1),\quad
 R_k^{(1)}\mapsto M_1=\operatorname{diag}(1,-1),\quad
 C_{01},C_{10},\sigma_{01}\mapsto J=\left(\begin{smallmatrix}0&1\\1&0\end{smallmatrix}\right).
\]
The structural laws hold: $M_0M_1=M_1M_0$, $J^2=I$ and $JM_0J=M_1$
give disjoint commutation, SWAP involutivity and wire relabelling;
both CNOT orientations map to $J$, as $\sigma_{01}C_{01}\sigma_{01}=C_{10}$ requires. Every unary identity has even $t$,
since Lemma~\ref{lem:winding} gives $m\mid2\phi+t$ and $m$ is even,
so its image is $M_i^t=I$. Scalars map to $I$. Thus all smaller-wire
equations hold and the assignment defines a homomorphism on $A_2$.

Now let $w\in K_2$. Its basis permutation has sign $(-1)^{c+\tau}$:
CNOT and SWAP each exchange one pair of basis states, a single-wire $X$
exchanges two, and rotations and scalars permute none. Since $w$
evaluates to $I$, $c+\tau$ is even. Moving the $J$ factors together
using $JM_iJ=M_{1-i}$ shows that the image of $w$ is diagonal.
Since $d_2=2^{k-1}$ is even for $k\ge2$ and $d_2\mid N$, $t$ is also
even. Each assigned reflection has determinant $-1$, so the image has
determinant $(-1)^{t+c+\tau}=1$ and is $I$ or $-I$: the square returns
either unchanged or with a half-turn. Define the half-turn bit $\epsilon$ by
$\epsilon=0$ for $I$ and $\epsilon=1$ for $-I$. Products add these bits modulo two,
and $\pm I$ commutes with every image, so $\epsilon$ is invariant
under conjugation by $A_2$.

\begin{center}
\begin{tabular}{@{}lc@{}}\toprule
Identity word & Record $(x,c,b_2,\epsilon)$\\\midrule
Relator of B1 & $(0,1,0,0)$\\
$W_2^{d_2}$  & $(0,0,1,0)$\\
Relator of B2 & $(0,0,0,1)$\\
Relator of BX & $(1,0,0,0)$\\\bottomrule
\end{tabular}
\end{center}
B1's relator has $c=2-1=1$ and no rotations, and its square image is $I$.
The word $W_2^{d_2}$ has $c=0$ and $b_2=1$; since $W_2$ maps to
$M_0M_1(JM_1J)=M_1$, its image is $M_1^{d_2}=I$.
B2's relator $C_{01}R_k^{(0)}C_{01}^{-1}(R_k^{(0)})^{-1}$ has
$c=t=0$ and image $JM_0JM_0=-I$. BX's relator has $x=1-2=-1$
and square image $I$.
In the linear family the first three words have independent records
$(c,b_2,\epsilon)$, so Lemma~\ref{lem:lower} requires at least three
binary equations; B1, B2 and F$_2$ attain this. In the affine family
all four records are independent, so at least four are required; the
same three equations together with BX attain this.

\subsection{Orientation of the binary blocks}
On three wires use the record $(c+\tau,b_3)\pmod2$ on $K_3$.
Signed counts and structural SWAP parity make it additive and
conjugation-invariant. The structural laws preserve gate counts and
$\tau$: different SWAP decompositions of a wire permutation have the
same parity. Lemma~\ref{lem:winding} shows that smaller-wire equations
preserve $b_3$. For $c+\tau$, Section~\ref{sec:binary-lower} proves that
every binary identity has $c+\tau$ even, and placement on three wires
changes neither count. Unary and scalar words contain no CNOTs or
structural SWAPs.

On three wires the sign formula of Section~\ref{sec:binary-lower}
(Figure~\ref{fig:square}) no longer holds: a CNOT exchanges two pairs of the eight
basis states, a permutation of sign $+1$, but still contributes one to $c$.
The T1 witness below has $c+\tau\equiv1\pmod2$, whereas every placed
two-wire identity has $c+\tau\equiv0\pmod2$.

Two identity words have independent records:
\begin{center}
\begin{tabular}{@{}lc@{}}\toprule
Identity word & Record $(c+\tau,b_3)$\\\midrule
Relator of T1 & $(1,0)$\\
$W_3^{d_3}$ & $(0,1)$\\\bottomrule
\end{tabular}
\end{center}
T1's relator $(C_{02}C_{12}C_{01})(C_{01}C_{12})^{-1}$ has signed CNOT
count $3-2=1$, no wire permutations and no rotations. In $W_3^{d_3}$,
every CNOT ladder is paired with its formal inverse, so $c=\tau=0$,
while $N=t=7d_3$ gives $b_3=1$. These records span $\F_2^2$, so
Lemma~\ref{lem:lower} requires at least two ternary equations in both
families; T1 and F$_3$ attain this.

\begingroup
\setlength{\intextsep}{6pt plus 2pt minus 2pt}
\begin{figure}[htbp]\centering
\scalebox{0.8}{\begin{tikzpicture}[font=\small,>=Stealth]
 \begin{scope}[shift={(0,0)}]
 \node at (0,1.8) {Binary: auxiliary square};
 \draw[thick] (-.9,-.9) rectangle (.9,.9);
 \foreach \x in {-.9,.9}\foreach \y in {-.9,.9}\fill (\x,\y) circle (2pt);
 \draw[blue!65!black] (-1.3,0)--(1.3,0);
 \draw[orange!80!black] (0,-1.3)--(0,1.3);
 \draw[dashed] (-1.15,-1.15)--(1.15,1.15) node[above right] {$J$};
 \node[anchor=west] at (1.3,0) {$R_k^{(1)}$};
 \node[anchor=west] at (.1,1.3) {$R_k^{(0)}$};
 \node at (0,-1.85) {$JM_0JM_0=-I$};
 \end{scope}
 \begin{scope}[shift={(6.8,0)}]
 \node at (0,1.8) {Ternary: binary-block orientation};
 \coordinate (a) at (-1.3,-.8);\coordinate (b) at (1.3,-.8);
 \coordinate (c) at (0,1.15);\coordinate (d) at (0,-.15);
 \draw (a)--(b)--(c)--cycle;\draw[dashed] (d)--(a) (d)--(b) (d)--(c);
 \foreach \v/\lab/\anchor in {a/00/east,b/01/west,c/10/south,d/11/north}
 {\fill (\v) circle (2pt);\node[anchor=\anchor] at (\v) {$\lab$};}
 \draw[->,blue!65!black,bend left=40,thick] (c) to (d);
 \node[align=center] at (0,-1.85) {CNOT exchanges $10,11$: sign $-1$.\\A single-wire $X$ exchanges two pairs: sign $+1$.};
 \end{scope}
\end{tikzpicture}}
\caption{The auxiliary square (binary records) and block-orientation
tetrahedron (ternary record).}
\label{fig:square}
\end{figure}
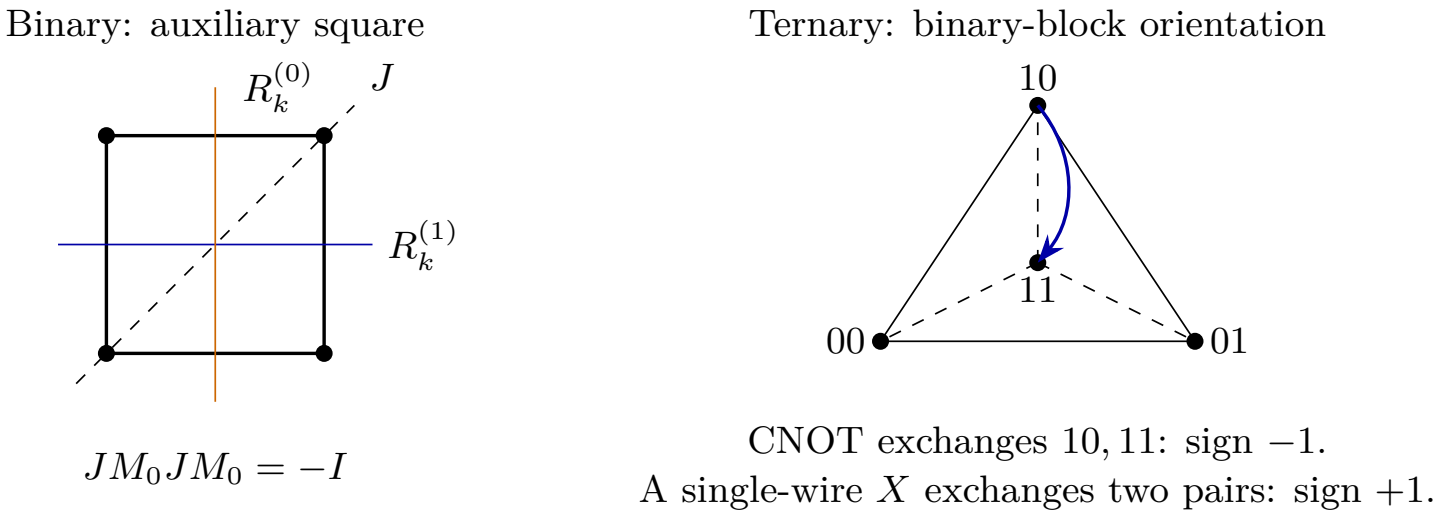
\endgroup
\FloatBarrier

For every $4\le n\le k+1$, winding supplies one further necessary
equation; combining these bounds by Lemma~\ref{lem:lower} with the
completeness theorem proves the per-arity counts and totals in
Theorem~\ref{thm:main}.

\label{end:maintext}
\clearpage\bibliography{references}

\begin{thebibliography}{10}

\bibitem{acr}
Matthew Amy, Jianxin Chen, and Neil~J. Ross.
\newblock A finite presentation of {CNOT-Dihedral} operators.
\newblock {\em Electronic Proceedings in Theoretical Computer Science}, 266:84--97, 2018.
\newblock \href {https://doi.org/10.4204/EPTCS.266.5} {\path{doi:10.4204/EPTCS.266.5}}.

\bibitem{amm}
Matthew Amy, Dmitri Maslov, and Michele Mosca.
\newblock Polynomial-time {$T$}-depth optimization of {Clifford+$T$} circuits via matroid partitioning.
\newblock {\em IEEE Transactions on Computer-Aided Design of Integrated Circuits and Systems}, 33(10):1476--1489, 2014.
\newblock \href {https://doi.org/10.1109/TCAD.2014.2341953} {\path{doi:10.1109/TCAD.2014.2341953}}.

\bibitem{am}
Matthew Amy and Michele Mosca.
\newblock {$T$}-count optimization and {Reed--Muller} codes.
\newblock {\em IEEE Transactions on Information Theory}, 65(8):4771--4784, 2019.
\newblock \href {https://doi.org/10.1109/TIT.2019.2906374} {\path{doi:10.1109/TIT.2019.2906374}}.

\bibitem{Blake2026prime}
Colin Blake.
\newblock Completeness for prime-dimensional phase-affine circuits.
\newblock In {\em Proceedings of the 23rd International Conference on Quantum Physics and Logic (QPL 2026)}, volume 456 of {\em Electronic Proceedings in Theoretical Computer Science}, pages 40--127, 2026.
\newblock \href {https://doi.org/10.4204/EPTCS.456.3} {\path{doi:10.4204/EPTCS.456.3}}.

\bibitem{blake}
Colin Blake.
\newblock Simpler presentations for many fragments of quantum circuits.
\newblock In {\em 11th International Conference on Formal Structures for Computation and Deduction (FSCD 2026)}, volume 378 of {\em Leibniz International Proceedings in Informatics (LIPIcs)}, pages 6:1--6:20. Schloss Dagstuhl -- Leibniz-Zentrum f{\"u}r Informatik, 2026.
\newblock \href {https://doi.org/10.4230/LIPIcs.FSCD.2026.6} {\path{doi:10.4230/LIPIcs.FSCD.2026.6}}.

\bibitem{cdp}
Alexandre Cl{\'e}ment, No{\'e} Delorme, and Simon Perdrix.
\newblock Minimal equational theories for quantum circuits.
\newblock In {\em Proceedings of the 39th Annual ACM/IEEE Symposium on Logic in Computer Science (LICS 2024)}, 2024.
\newblock \href {https://doi.org/10.1145/3661814.3662088} {\path{doi:10.1145/3661814.3662088}}.

\bibitem{clementComplete}
Alexandre Cl{\'e}ment, Nicolas Heurtel, Shane Mansfield, Simon Perdrix, and Beno{\^i}t Valiron.
\newblock A complete equational theory for quantum circuits.
\newblock In {\em 2023 38th Annual ACM/IEEE Symposium on Logic in Computer Science (LICS)}, pages 1--13. IEEE, 2023.
\newblock \href {https://doi.org/10.1109/LICS56636.2023.10175801} {\path{doi:10.1109/LICS56636.2023.10175801}}.

\bibitem{cockettCnot}
Robin Cockett, Cole Comfort, and Priyaa Srinivasan.
\newblock The category {CNOT}.
\newblock In Bob Coecke and Aleks Kissinger, editors, {\em Proceedings of the 14th International Conference on Quantum Physics and Logic (QPL 2017)}, volume 266 of {\em Electronic Proceedings in Theoretical Computer Science}, pages 258--293, 2018.
\newblock \href {https://doi.org/10.4204/EPTCS.266.18} {\path{doi:10.4204/EPTCS.266.18}}.

\bibitem{cross}
Andrew~W. Cross, Easwar Magesan, Lev~S. Bishop, John~A. Smolin, and Jay~M. Gambetta.
\newblock Scalable randomised benchmarking of non-{Clifford} gates.
\newblock {\em npj Quantum Information}, 2:16012, 2016.
\newblock \href {https://doi.org/10.1038/npjqi.2016.12} {\path{doi:10.1038/npjqi.2016.12}}.

\bibitem{cgk}
Shawn~X. Cui, Daniel Gottesman, and Anirudh Krishna.
\newblock Diagonal gates in the {Clifford} hierarchy.
\newblock {\em Physical Review A}, 95(1):012329, 2017.
\newblock \href {https://doi.org/10.1103/PhysRevA.95.012329} {\path{doi:10.1103/PhysRevA.95.012329}}.

\bibitem{gc}
Shelly Garion and Andrew~W. Cross.
\newblock Synthesis of {CNOT-Dihedral} circuits with optimal number of two qubit gates.
\newblock {\em Quantum}, 4:369, 2020.
\newblock \href {https://doi.org/10.22331/q-2020-12-07-369} {\path{doi:10.22331/q-2020-12-07-369}}.

\bibitem{lafont}
Yves Lafont.
\newblock Towards an algebraic theory of {Boolean} circuits.
\newblock {\em Journal of Pure and Applied Algebra}, 184(2--3):257--310, 2003.
\newblock \href {https://doi.org/10.1016/S0022-4049(03)00069-0} {\path{doi:10.1016/S0022-4049(03)00069-0}}.

\bibitem{makaryClifford}
Justin Makary.
\newblock Minimum presentations of real and complex {Clifford} operators, 2026.
\newblock \href {https://arxiv.org/abs/2612.04550} {\path{arXiv:2612.04550}}.

\end{thebibliography}
\clearpage\appendix
\section{Positive circuit equations}\label{app:positive}
Both lists have positive spellings.
To interpret them in a monoidal category without built-in inverses,
first use the scalar and unary order equations to make those generators
invertible. In its positive spelling, the direct rule F$_2$ reads
\[
(cR_k^{(1)}c)^{m/2}=(R_k^{(0)})^{m/2}(R_k^{(1)})^{m/2}.
\]
The right side is invertible by F$_1$. An element with an invertible
positive power is itself invertible, so $cR_k^{(1)}c$ is invertible.
If $z=(cR_k^{(1)}c)^{-1}$, then $zcR_k^{(1)}$ is a left inverse of $c$ and
$R_k^{(1)}cz$ a right inverse. They coincide, so $c$ is invertible.
B1 now gives $c^2=I$. All generators are units, so all the groupoid
derivations above apply to these same words. This proves the upper bound
in positive syntax.

For the lower bound, consider any sound and complete positive list.
Every primitive generator $g$ has a positive circuit $u$ representing
its inverse: use $R_k^{m-1}$ and $\zeta^{m-1}$ for rotations and
scalars, and $X$ and CNOT themselves. Completeness derives
$gu=ug=I$. After adjoining formal inverses, these equations give
$g^{-1}=u$, so every circuit equality reduces to a positive one
and is derivable from the same list. Thus the list is also complete
under our groupoid conventions, and Section~\ref{sec:lower}'s lower
bounds apply. No extra equations or wires have been added. Together
with the upper bound, this proves the same two minima in positive syntax.

\section{Additional named rotations}\label{app:additional-rotations}
Different dyadic precisions may be named in the same signature.
\begin{corollary}\label{cor:mixed}
Fix a highest rotation $R_K$ with $K\ge2$ and $h$ distinct additional
primitive rotations $R_j$, $1\le j<K$. The minimum is $K+4+h$ in the linear
family and $K+8+h$ in the affine family. A minimum presentation adds
the $h$ defining equations $R_j=R_K^{2^{K-j}}$.
The exclusion in Section~\ref{sec:conventions} concerns the highest precision;
an additional $R_1=Z$ is allowed.
\end{corollary}
For example, naming $S$ separately
in CNOT+$T$ raises the minimum from seven to eight, using $S=T^2$;
the corresponding affine minimum rises from eleven to twelve.

\begin{proof}
Substitution eliminates each added primitive, so Theorem~\ref{thm:main}
proves completeness. For necessity put $m=2^K$, let $t$ count $R_K$
and $t_j$ count each added primitive, and set
\[
                 \widetilde N=2\phi+t+\sum_j2^{K-j}t_j.
\]
A unary identity has $m\mid \widetilde N$, and in the affine case $x$
is even. The unary maps
\[
 (\widetilde N/m,(t_j)_j),\qquad (x/2,\widetilde N/m,\phi,(t_j)_j)\pmod2
\]
are conjugation-invariant and are unchanged by scalar equations. The original
unary witnesses give independent images in the old coordinates, while
$R_jR_K^{-2^{K-j}}$ gives its own new coordinate vector. Thus the unary
lower bound increases by $h$. After granting the entire unary theory,
each newly named $R_j$ can be replaced by its prescribed power
$R_K^{2^{K-j}}$. This substitution and the inclusion of the original
gates are inverse on circuit classes modulo the smaller-wire equations.
They preserve evaluation, so the groups $A_n$ and their kernels $K_n$
are unchanged at every $n\ge2$. The additional names therefore create
no further higher-arity requirement. The scalar bound is unchanged too.
Adding the bounds proves the assertion.
\end{proof}

\clearpage\section{Comparison with earlier presentations at \texorpdfstring{\(k=3\)}{k=3}}\label{app:acr-comparison}
At $k=3$, our affine list recovers the presentation of
Amy--Chen--Ross~\cite[Figure 1]{acr}. Table~\ref{tab:acr-correspondence}
also matches Blake's eleven rules~\cite[Figure 7]{blake}.
Equivalence here allows the other retained equations and structural
wire permutations.
\begin{table}[htbp]\centering\small
\setlength{\tabcolsep}{4pt}
\begin{tabular}{@{}lll p{.48\linewidth}@{}}
\toprule
Our rule & ACR & Blake & Relation between the forms\\
\midrule
F$_1$ & R7 & $(T^8)$ & Rotation order\\
B1 & R4, R5 & (B) & One equation supplies both ACR rules\\
B2 & R12 & (CPh) & Equivalent using CNOT involutivity\\
T1 & R6 & (I) & Rearranged using CNOT involutivity\\
D0 & R10 & $(\omega^8)$ & Scalar order\\
DXR & R11 & (TX) & Rearranged using rotation order\\
DX & R1 & $(X^2)$ & $X$ involutivity\\
BX & R3; R2 & (XC) & R2 follows using DX and CNOT involutivity\\
F$_2$ & R8 & (ZC) & Pair reduction; Blake's $Z$ is $T^4$\\
F$_3$ & R9 & $(C^2T)$ & Triple reduction, then pair reductions\\
F$_4$ & R13 & $(C^3T)$ & Four-bit elimination, then smaller reductions\\
\bottomrule
\end{tabular}
\caption{Correspondence at $k=3$: our eleven rules, the thirteen
Amy--Chen--Ross rules and Blake's eleven rules.}
\label{tab:acr-correspondence}
\end{table}
\FloatBarrier
Blake's scalar $\omega_8$ is our $\zeta$. Both counts include its
zero-wire order equation and $X^2=I$; both treat wire permutations
as structural and expand defined gates without counting additional
equations.

Section~\ref{sec:derive} gives the forward classical deductions.
Conversely, write $c=C_{01}$, $\sigma=\sigma_{01}$ and $e=c\sigma$.
CNOT involutivity and the three-CNOT expression for SWAP
give $(c\sigma)^3=I$ and hence
$e^2=e^{-1}=\sigma c=\sigma e\sigma$, recovering B1.

\subsection{The pair and triple equations}\label{app:pair-triple-equations}
For example, at $k=3$, the pair rule is $P_{\{i,j\}}^4=(T^{(i)})^4(T^{(j)})^4$,
where $T^{(i)}=R_3^{(i)}$. The triple rule first gives
\[
P_{\{i,j,\ell\}}^2
=(T^{(i)})^{-2}(T^{(j)})^{-2}(T^{(\ell)})^{-2}
 P_{\{i,j\}}^{-2}P_{\{i,\ell\}}^{-2}P_{\{j,\ell\}}^{-2}.
\]
Using the pair rule on its three negative pair powers, and $(T^{(i)})^8=I$,
this becomes
\[
P_{\{i,j,\ell\}}^2
=(T^{(i)})^6(T^{(j)})^6(T^{(\ell)})^6
 P_{\{i,j\}}^2P_{\{i,\ell\}}^2P_{\{j,\ell\}}^2.
\]
These are the pair and triple exponent reductions of
Amy--Chen--Ross~\cite[Figure 1]{acr}.

\clearpage
\subsection{The four-bit equation}
\begin{figure}[!ht]
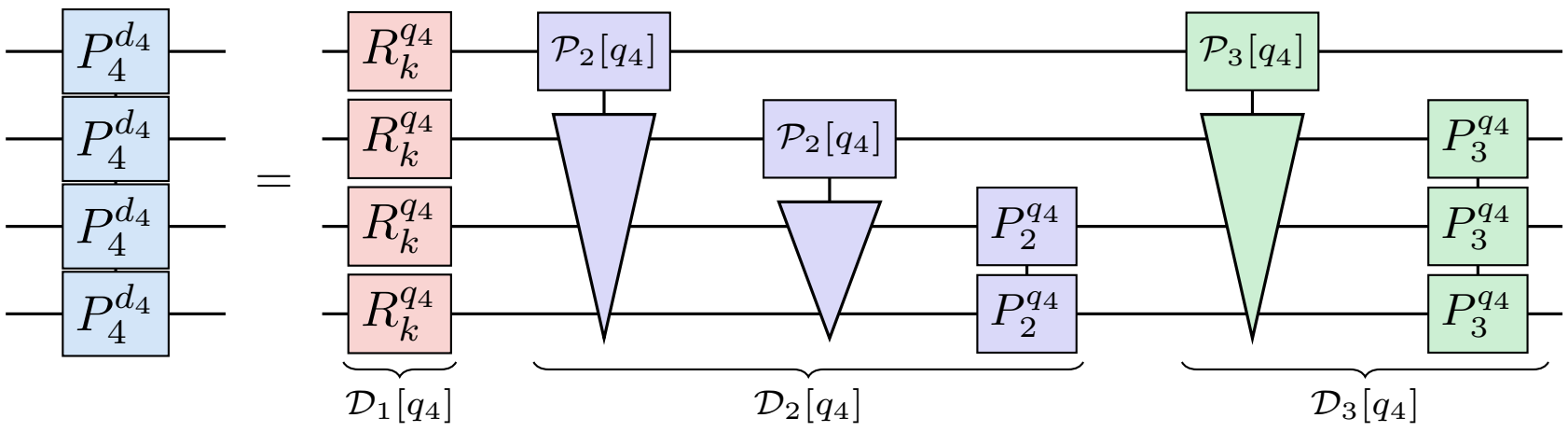
\centering\GroupedFourBitRule
\caption{F$_4$ grouped into the previously defined collections, for
$k\ge3$. The right side is
$\mathcal D_1[q_4];\mathcal D_2[q_4];\mathcal D_3[q_4]$:
a unary column, the pair triangles, and the triple triangles.
Every bracket $[q_4]$ sets the exponent of each constituent parity
circuit to $q_4$. Single-completion triangles are drawn as parity
circuits. This is the same equation, with no normalization assumed.}
\label{fig:shared-rule}
\end{figure}

\begin{figure}[!ht]
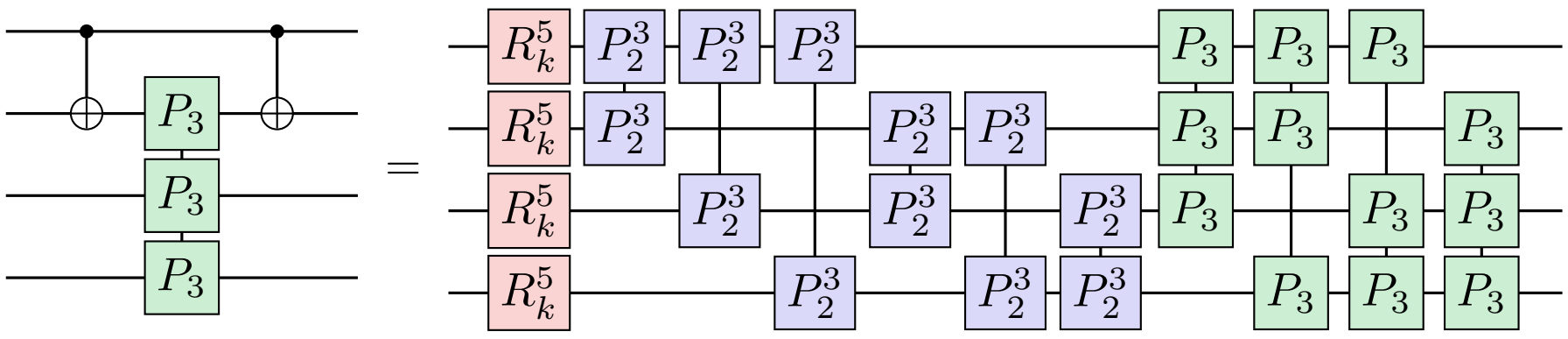
\centering\SourceCutoffExample
\caption{The four-bit reduction at $k=3$, after the smaller phase
powers have been reduced. This is R13 of Amy--Chen--Ross in our
uniform $P$ notation, with $R_3=T$.}
\label{fig:source-cutoff}
\end{figure}

Figure~\ref{fig:shared-rule} displays F$_4$ using the defined phase
collections. At $k=3$, $d_4=1$ and $q_4=7$: each proper-subset
parity on the right initially has exponent $7$.
\FloatBarrier
Their four-bit rule R13 is obtained in the same way from F$_4$.
First, CNOT transport rewrites its left side as $P_{\{0,1,2,3\}}$.
Equation F$_4$ replaces this by all proper-subset phases
with exponent $7$. Reducing each triple from exponent $7$ to $1$
uses the reduced triple equation of Appendix~\ref{app:pair-triple-equations} three times, adding $18\equiv2\pmod8$
to each singleton exponent and $6\equiv-2\pmod8$ to each pair exponent. Each singleton belongs to three triples and
each pair belongs to two, so its new exponent is respectively
$-1+3\cdot2=5$ or $-1-2\cdot2=-5\equiv3\pmod8$.
This gives exactly Figure~\ref{fig:source-cutoff}.
The equations F$_4$ and R13 are interderivable using
Lemma~\ref{lem:parity} and F$_1$--F$_3$.
\FloatBarrier

\clearpage\section{All-parities circuits used in the proofs}\label{sec:blocks}
\begin{figure}[htbp]
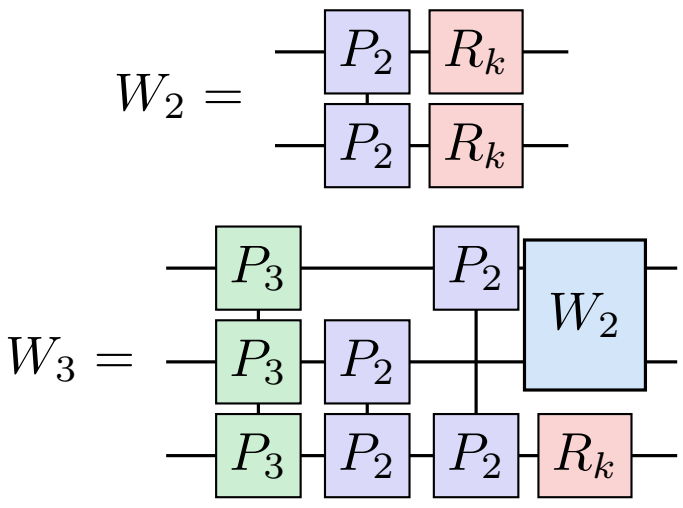
\centering\FlatExamples
\caption{The auxiliary all-parities circuits. Each selected subset occurs once. In the lower
row, the four parities using wire 2 are followed by $W_2$ on wires 0 and 1.
The final $W_2$ box is a defined subcircuit, not an additional gate.}
\label{fig:flats}
\end{figure}

At width $r$, write $W_r=W_{\{0,\ldots,r-1\}}$ for the all-parities
circuit of Lemma~\ref{lem:carry}. It contains every nonempty parity on its wires,
once each. To specify its literal spelling, order subsets by their
binary masks $\sum_{i\in A}2^i$ and take
\[
W_r=\prod_{\varnothing\ne A\subseteq\{0,\ldots,r-1\}}P_A
\quad\text{in increasing mask order}.
\]
The drawing therefore reads these factors in decreasing mask order.
Figure~\ref{fig:flats} displays $W_2$ and groups $W_3$ by whether the
parity uses its last wire.
\FloatBarrier
This grouping gives the general recursion
\[
W_r=(W_{r-1}\otimes I)
\prod_{B\subseteq\{0,\ldots,r-2\}}P_{B\cup\{r-1\}},\qquad W_1=R_k,
\]
with the second product again in increasing mask order. No commutation
is needed for this equality of spellings.

On any nonzero $r$-bit input, exactly $2^{r-1}$ of its nonempty parities
are one. Hence $W_r$ has phase $\zeta^{2^{r-1}}$ on every such input
and phase one on the all-zero input. For $1\le r\le k+1$,
$d_r2^{r-1}=2^k$, so $W_r^{d_r}$ evaluates to $I$.
Lemma~\ref{lem:carry} proves that these identities are equivalent to the
direct phase equations F$_r$. They are useful both for
normalization and as the lower-bound witnesses. In particular, the last
identity is $W_{k+1}=I$.

\clearpage\section{Circuit examples}\label{app:parity-examples}
The following examples illustrate the recursive collections, the small
phase reductions and complete normalization in the linear and affine families.

\subsection{A complete triple layer}
\begin{figure}[htbp]
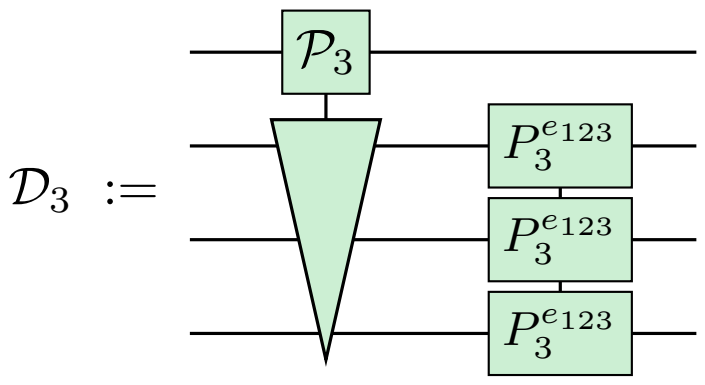
\centering\CompactLayerExample
\caption{The complete triple layer on four wires: one triangle fixes
wire \(0\), and the final circuit supplies the remaining triple \(123\).}
\label{fig:phase-layers}
\end{figure}

Figure~\ref{fig:phase-layers} shows $\mathcal D_3$ on four wires.
\FloatBarrier

\subsection{A four-bit recursive collection}
\begin{figure}[!htbp]
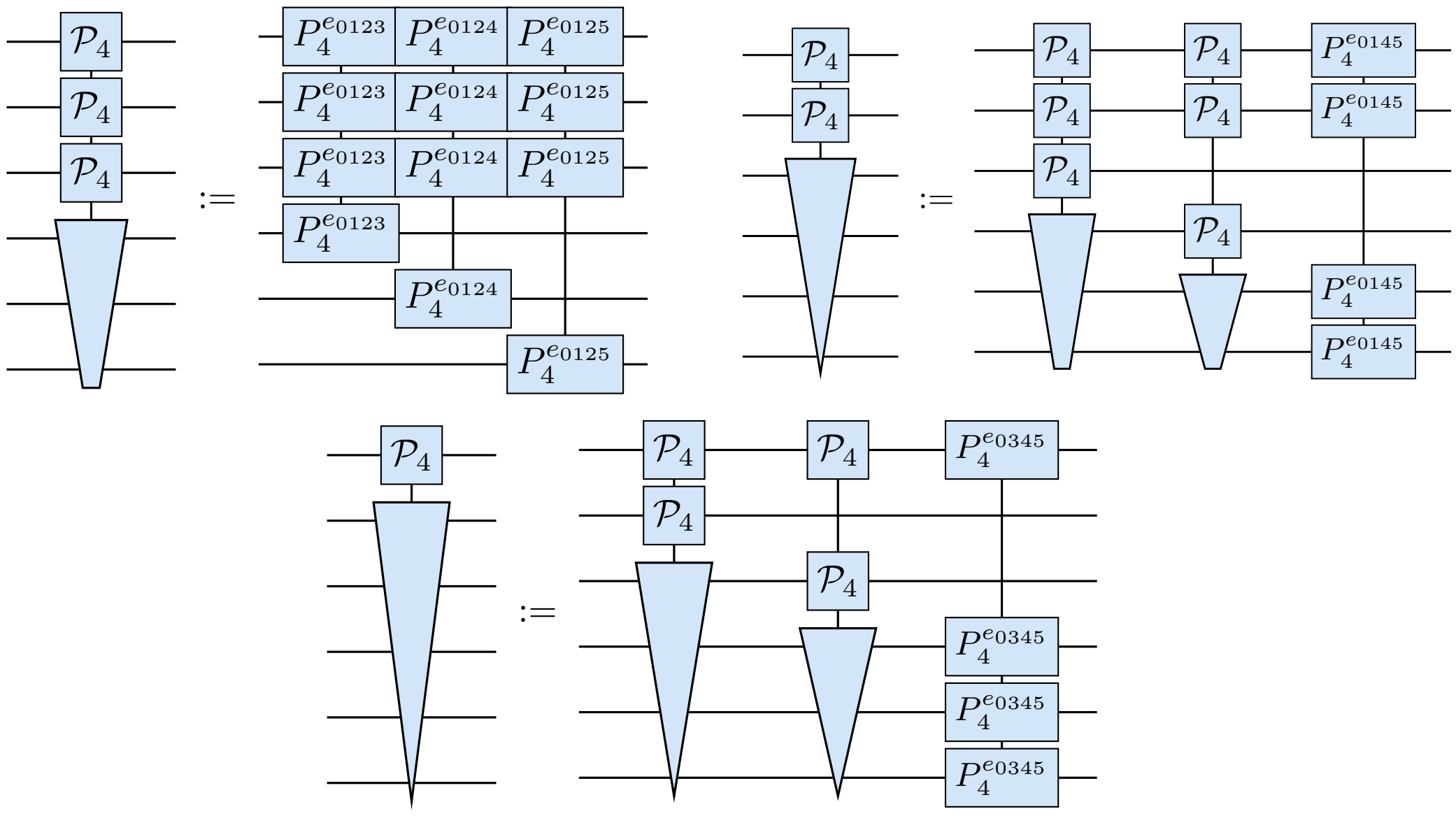
\centering\FourBitCollections
\caption{The four-bit recursion on six wires. Top left: three fixed
ports and one varying port. Top right: two fixed ports, grouping sweeps
over the third. Bottom: one fixed port, grouping triangles over the second.
Calligraphic $\mathcal P_4$ labels collections; each connected column
labelled $P_4^{e_A}$ is one parity circuit, not a controlled rotation.
All displayed equalities are expansions of the recursive definition.}
\label{fig:four-bit}
\end{figure}

On wires $0,\ldots,5$, fix $0,1,2$ and sweep the fourth wire through
$3,4,5$. This gives a four-bit sweep. Fixing only $0,1$ groups three
such sweeps, containing $3$, $2$ and $1$ parity circuits, respectively.
Fixing only $0$ groups those triangles once more, giving $10$ parity
circuits. Figure~\ref{fig:four-bit} displays these three levels.
The whole layer $\mathcal D_4$ then repeats the last construction with
first wire $0$, $1$ and $2$, containing $10+4+1=15$ circuits in total.
Its exponent-reduced layer occurs in normal forms when $k\ge4$.
\FloatBarrier

\clearpage
\subsection{Small instances of the phase equations}
\begin{figure}[!ht]
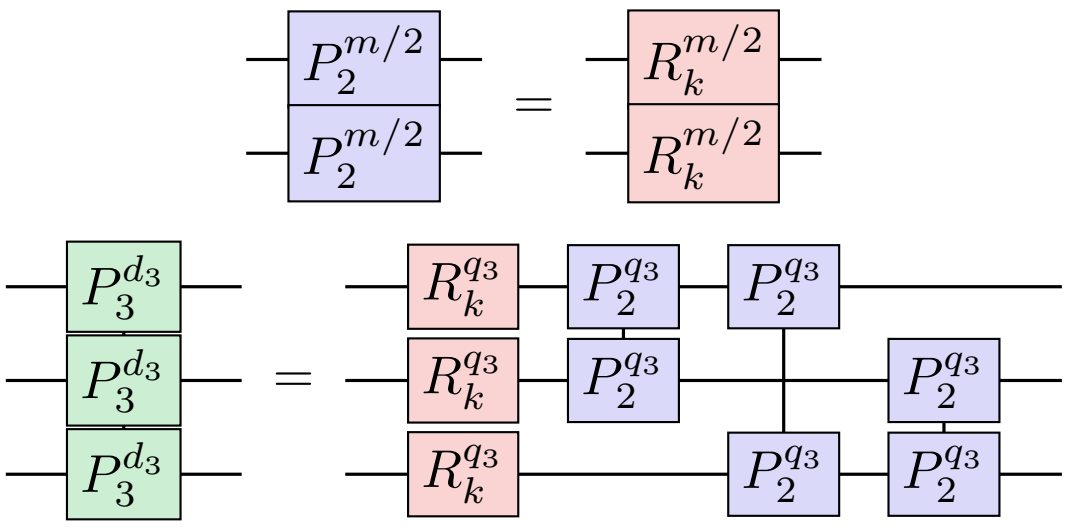
\centering\DirectReductionExamples
\caption{The two- and three-bit phase reductions, uniform in $k$.
Here $d_3=2^{k-2}$ and $q_3=m-d_3$. These are instances of the one
indexed family in the presentation. All powers are nonnegative.}
\label{fig:direct-examples}
\end{figure}

Figure~\ref{fig:direct-examples} gives the cases $r=2,3$ of the
general row F$_r$ in Figure~\ref{fig:rules}. The four-bit case appears
in Appendix~\ref{app:acr-comparison}, Figure~\ref{fig:shared-rule}.
\FloatBarrier
\subsection{A worked normalization}\label{app:worked-normalization}
\begin{figure}[htbp]
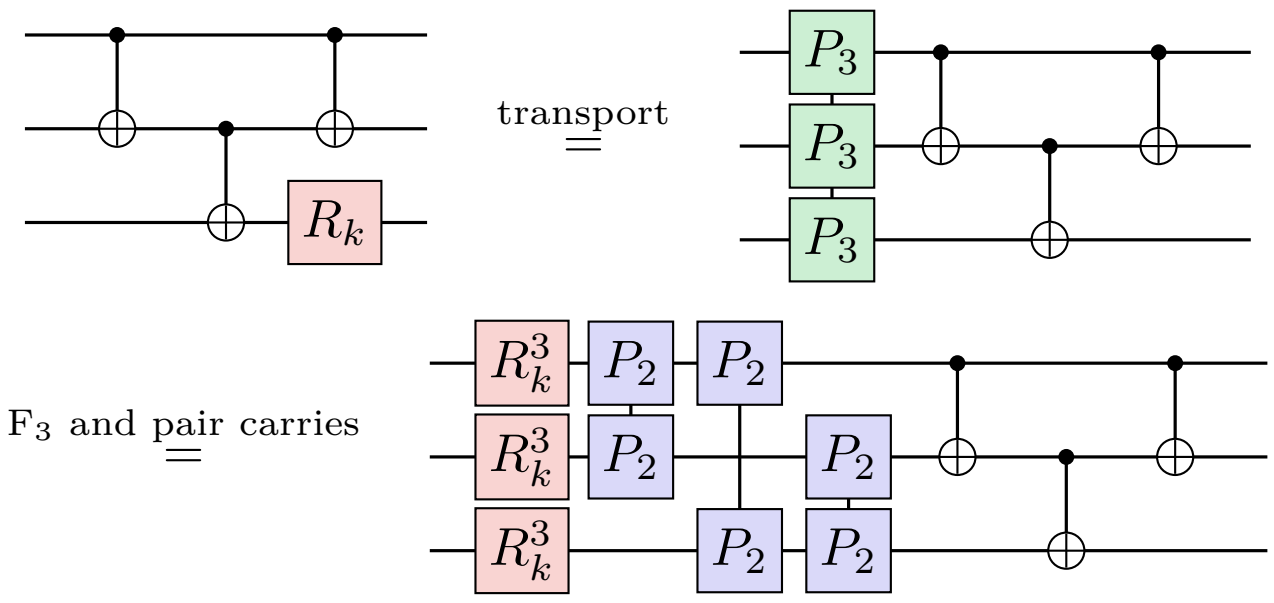
\centering\WorkedParityExample
\caption{One phase absorbed into a classical circuit at $k=2$. The
three chronological CNOTs compute $x_0\oplus x_1\oplus x_2$ on wire 2.
Moving the final rotation to the left gives that triple parity; F$_3$
replaces it by the six proper-subset phases. The ordinary pair carry
then gives the displayed reduced exponents. The classical circuit is
unchanged here; the calculation below puts it into ladder normal form.}
\label{fig:worked}
\end{figure}

Work at $k=2$, so $m=4$, $\zeta=i$, $d_1=4$, $d_2=2$ and $d_3=1$.
All layers in this subsection act on wires $0,1,2$.
Write $P_{012}=P_{\{0,1,2\}}$ and $P_{ij}=P_{\{i,j\}}$, and put
$L:=(C_{01};C_{12};C_{01})$.
We normalize $(L;R_2^{(2)})$ completely, then insert $X_2$ immediately
before its final rotation to illustrate the affine case.
Figure~\ref{fig:worked} shows the transport and phase collection.
\FloatBarrier

\paragraph*{Transport and phase reduction.}
The block $L$ sends $x$ to
$(x_0,x_1,x_0\oplus x_1\oplus x_2)$, so Lemma~\ref{lem:parity} gives
$(L;R_2^{(2)})=(P_{012};L)$.
At $k=2$, F$_3$ gives $P_{012}=(\mathcal D_1[3];\mathcal D_2[3])$.
For each pair $\{i,j\}$, F$_2$ gives
\[
P_{ij}^{2}=\bigl((R_2^{(i)})^2;(R_2^{(j)})^2\bigr).
\]
Apply this once to each pair exponent $3$, leaving exponent $1$.
Each wire belongs to two pairs, so its singleton exponent rises from
$3$ to $3+2+2=7$. Using commutation and then F$_1$, the phase collection is
\[
P_{012}
=\bigl(\mathcal D_1[3];\mathcal D_2[3]\bigr)
=\bigl(\mathcal D_1[7];\mathcal D_2[1]\bigr)
=\bigl(\mathcal D_1[3];\mathcal D_2[1]\bigr).
\]
\paragraph*{Classical ladders.}
In chronological order, T1 reads
$(C_{01};C_{12};C_{02})=(C_{12};C_{01})$.
Prepending $C_{01}$ and using the CNOT involutivity derived in
Section~\ref{sec:derive} gives $L=(C_{12};C_{02})$.
Since $L^{-1}=L$, taking inverses gives also $L=(C_{02};C_{12})$.
Its ladder spelling is
\[
\begin{aligned}
\mathcal L_1&=I,\qquad
\mathcal L_2=(\sigma_{01};\sigma_{01}),\\
\mathcal L_3&=(\underbrace{\sigma_{12};\sigma_{01}}_{\text{ascending}};
\underbrace{\sigma_{01};C_{01};\sigma_{12};C_{12}}_{\text{descending}}).
\end{aligned}
\]
Both descents are full: $\ell=1$ for $\mathcal L_2$ and $\ell=2$ for
$\mathcal L_3$. All ascending bits are zero; the descending bits are
$0$ for $\mathcal L_2$ and $(1,1)$ for $\mathcal L_3$.
Thus $\mathcal L_2=I$, while cancelling the adjacent $\sigma_{01}$s
and relabelling wires gives
$\mathcal L_3=(\sigma_{12};C_{01};\sigma_{12};C_{12})
=(C_{02};C_{12})=L$.
The complete linear normal form is therefore
\[
(L;R_2^{(2)})
=\bigl(\mathcal D_1[3];\mathcal D_2[1];
\mathcal L_1;\mathcal L_2;\mathcal L_3\bigr).
\]
The singleton exponent $3<4$ and pair exponent $1<2$ are in range,
the layers use lexicographic order, and the displayed stair parameters
specify the classical part of Definition~\ref{def:normal}.

\paragraph*{The affine variant.}
Now normalize $(L;X_2;R_2^{(2)})$.
DXR and F$_1$ give
$(X_2;R_2^{(2)})=(\zeta;(R_2^{(2)})^3;X_2)$.
Moving the scalar to the front and applying Lemma~\ref{lem:parity} gives
\[
(L;X_2;R_2^{(2)})=(\zeta;P_{012}^{3};L;X_2).
\]
Cube the reduced expression for $P_{012}$ above and commute its phases.
Each pair again has exponent $3$, so one carry per pair adds $4$ to
each singleton exponent. F$_1$ then reduces $13$ to $1$:
\[
P_{012}^{3}
=\bigl(\mathcal D_1[9];\mathcal D_2[3]\bigr)
=\bigl(\mathcal D_1[13];\mathcal D_2[1]\bigr)
=\bigl(\mathcal D_1[1];\mathcal D_2[1]\bigr).
\]
Using the same ladders, the complete affine normal form is
\[
(L;X_2;R_2^{(2)})
=\bigl(\zeta;\mathcal D_1[1];\mathcal D_2[1];
\mathcal L_1;\mathcal L_2;\mathcal L_3;X_2\bigr).
\]
Here $\alpha=1$ and $b=(0,0,1)$; every singleton and pair exponent is $1$.
The scalar $\zeta$ is retained, as required by the exact-phase convention.

\end{document}